\documentclass[11pt,a4paper]{article}
\usepackage[T1]{fontenc}
\usepackage[utf8]{inputenc}
\usepackage{lmodern}
\usepackage[top=25mm,bottom=25mm,left=25mm,right=25mm,footskip=12mm]{geometry}
\usepackage{mathtools,amssymb,amsthm}
\usepackage{microtype,booktabs,array,enumitem,needspace}
\usepackage{tikz}
\usepackage[font=small,labelfont=bf,labelsep=period]{caption}
\usepackage{xurl}
\usepackage[hidelinks]{hyperref}
\hypersetup{
  pdftitle={Secret Sharing for One-Element Extensions of Matroid Ports},
  pdfauthor={Yifan Huang and Qi Chen},
  pdfsubject={Secret sharing, matroid ports, and information inequalities},
  pdfkeywords={secret sharing, information ratio, matroid port, polymatroid, multilinear representation}}
\definecolor{teal}{HTML}{126265}
\definecolor{blueink}{HTML}{24496D}
\theoremstyle{plain}
\newtheorem{theorem}{Theorem}
\newtheorem{corollary}{Corollary}
\newtheorem{lemma}{Lemma}
\theoremstyle{definition}
\newtheorem{example}{Example}
\newcommand{\A}{\mathcal A}
\newcommand{\B}{\mathcal B}
\newcommand{\G}{\mathcal G}
\newcommand{\F}{\mathbb F}
\newcommand{\cl}{\operatorname{cl}}
\newcommand{\Tr}{\operatorname{Tr}}
\newcommand{\ind}[1]{\mathbf 1_{\{#1\}}}
\newcommand{\starA}{\widehat{\A}_B}
\newcommand{\Ct}{\mathrm{C}_t}
\newcommand{\Ca}{\mathrm{C}_{\mathrm{all}}}
\newcommand{\Cm}{\mathrm{C}_1}
\newcommand{\tf}{\widetilde f}
\newcommand{\Sh}{\mathcal R_{\mathrm{Sh}}}
\newcommand{\Perf}{\mathcal R_{\mathrm{perf}}}
\numberwithin{equation}{section}
\allowdisplaybreaks[1]
\setlist[enumerate]{label=\textup{(\roman*)},itemsep=2pt,topsep=4pt,leftmargin=2em}
\renewcommand{\arraystretch}{1.1}
\title{\vspace{-1.6em}\bfseries\LARGE
  Secret Sharing for One-Element Extensions\\[3pt]
  of Matroid Ports}
\author{Yifan Huang \quad and \quad Qi Chen\\[4pt]
  \normalsize School of Telecommunications Engineering, Xidian University, China\\[1pt]
  \small \href{mailto:25011210789@stu.xidian.edu.cn}{\texttt{25011210789@stu.xidian.edu.cn}}
  \qquad \href{mailto:qichen@xidian.edu.cn}{\texttt{qichen@xidian.edu.cn}}}
\date{\normalsize 17 December 2026 \quad (revised 20 December 2026)}
\begin{document}
\maketitle
\begin{abstract}
How small can a new participant's share be when each original
participant has a storage limit? We characterize share-size tradeoffs
for two classes of one-element extensions of matroid ports. In the first,
the new participant can recover the secret with any group whose
intersection with a selected set has rank at least $t$. Under a rank
condition on contractions, we determine the exact Shannon region for
the budgets $\alpha$ on the selected participants, $\beta$ on the
remaining original participants, and $\gamma$ on the new participant.
Let $m$ be the rank of the selected set
together with the dealer in a reduced matroid. For $k=m-t$ we prove
$\gamma+(k-1)\alpha\ge 2k-1$ and identify when $\alpha+\beta\ge3$
is also necessary. In the second class, the new participant forms a star with $k\ge2$
leaves that together are unqualified. Of these leaves, $k-1$ belong to
every original minimal qualified set and one belongs to some but not
all. We determine the full region of individual share sizes and obtain
the Shannon information ratio $2-1/(k+1)$. For both classes we give
conditions under which multilinear schemes attain the Shannon bounds.
\end{abstract}

\section{Introduction}\label{sec:intro}
In a perfect secret-sharing scheme, every qualified group recovers the
secret and every unqualified group learns nothing about it. The
\emph{information ratio} is the largest share entropy divided by the
secret entropy. A common storage limit treats all participants alike.
If each original participant can store at most $\alpha$ times the
secret entropy, how much must a new participant store?

Consider the king-and-pawns access structure with $s\ge2$ pawns.
All $s$ pawns together can recover the secret, as can the king with any
one pawn. Metcalf-Burton \cite{Metcalf2008} proved that the optimal
information ratio is $2-1/(s-1)$. Give each pawn a budget $\alpha$
and the king a budget $\gamma$. The sum bound in the proof of
\cite[Theorem~4]{Metcalf2008} and the two schemes constructed there
also give the exact tradeoff in the closed region. For
$\alpha,\gamma\ge1$, the remaining constraint is
\begin{equation}\label{eq:kingintro}
                  \gamma+(s-2)\alpha\ge 2s-3.
\end{equation}
At $\alpha=1$ the king needs a share of size $s-1$ in units of the secret
entropy. At $\alpha=2$ a single unit suffices. Setting $\alpha=\gamma$
recovers the usual information ratio. We show how the same linear
tradeoff arises from circuits in a matroid and identify when additional
constraints are necessary.

\subsection{Background and related work}
The family $\A$ of qualified sets is the \emph{access structure}.
Let $\rho^*_{\A}$ be the infimum of the information ratio over perfect
schemes for $\A$. Replacing entropy functions by polymatroids with the
same access constraints gives the best Shannon-type lower bound on
$\rho^*_{\A}$. We call this bound $\rho_{\A}$ the \emph{Shannon
information ratio}.

Shamir's polynomial construction \cite{Shamir1979} gives an ideal scheme
for every threshold access structure. Blakley \cite{Blakley1979}
independently introduced a geometric approach.

Brickell and Davenport
\cite{BrickellDavenport1991} showed that every access structure admitting
an ideal scheme is a matroid port. A nontrivial matroid port has Shannon
information ratio one, and a multilinear representation over a finite field
yields an ideal scheme \cite{BeimelEtAl2014}. Using Seymour's forbidden
minors for matroid ports \cite{Seymour1976}, Mart\'i-Farr\'e and
Padr\'o \cite{MartiPadro2010} proved that every nontrivial access
structure that is not a matroid port has $\rho_{\A}\ge3/2$. Thus
\[
                  \rho_{\A}=1\qquad\text{or}\qquad \rho_{\A}\ge3/2 .
\]
The analogous gap fails for $\rho^*_{\A}$. The ports of the V\'amos
matroid have optimal information ratios strictly between $1$ and $3/2$
\cite{MartiPadro2010,MetcalfVamos2011}.

Several families have a common value $\rho=\rho^*=2-1/k$ for an
integer $k\ge1$. The parameter has different combinatorial meanings
in different families. For a tree $T$, let $c(T)$ denote the largest size
of a connected vertex set in which every vertex has a neighbor outside
the set. Csirmaz and Tardos \cite{CsirmazTardos2013} showed that $k=c(T)$.
For a bipartite access structure, the two coordinates of a point count
participants from each class. Farr\`as, Metcalf-Burton, Padr\'o, and
V\'azquez \cite[Theorem~5]{Bipartite2012} obtained $k=r-t$ when the
minimal points are $(t,u)$ and $(r,0)$ with $1\le t<r$ and $u\ge1$.
Table~\ref{tab:known} places the special cases used below in this context.

\begin{table}[htbp]
\centering
\caption{Selected access structures with matching Shannon and optimal
information ratios. Graph edges are the minimal qualified sets.
Both $P_n$ and $C_n$ have $n$ vertices.}
\label{tab:known}
\small
\setlength{\tabcolsep}{4pt}
\begin{tabular*}{\linewidth}{@{\extracolsep{\fill}}lcl@{}}
\toprule
Access structure & $\rho=\rho^*$ & Source\\
\midrule
Nonempty multilinearly representable port & $1$ & Beimel et al.~\cite{BeimelEtAl2014}\\
$P_n$ for $n\ge4$, $C_n$ for $n\ge5$ & $3/2$ & Stinson~\cite{Stinson1994}\\
Tree $T$ with at least one edge & $2-1/c(T)$ & Csirmaz and Tardos~\cite{CsirmazTardos2013}\\
King and $s$ pawns, $s\ge2$ & $2-1/(s-1)$ & Metcalf-Burton~\cite{Metcalf2008}\\
Minimal points $(t,u),(r,0)$ & $2-1/(r-t)$ & Farr\`as et al.~\cite{Bipartite2012}\\
Friendship graph $F_m$, $m\ge1$ & $2-1/m$ & Bagherpour et al.~\cite{BagherpourJanbazZaghian2019}\\
\bottomrule
\end{tabular*}
\end{table}

\subsection{Our results}
Let $\A$ be the port at $0$ of a matroid $Q$ on $\{0\}\cup E$. Thus
$X\subseteq E$ qualifies precisely when $X$ spans $0$. Add a participant
$p$ and keep the qualification rule on $E$ unchanged. We study two
ways in which the structure of $Q$ controls the possible share sizes.

\paragraph{A rank threshold on a selected set.}
Fix $B\subseteq E$ and an integer $t\ge1$. An unqualified set $X$ becomes
qualified on adjoining $p$ exactly when $r_Q(X\cap B)\ge t$.
For $t=1$ and a loopless matroid, this adds a star with center $p$ and
leaves $B$. Taking $B=E$ gives the extension generated by unqualified
independent sets of size $t$ together with $p$.

Theorem~\ref{thm:threshold} gives a necessary and sufficient system of
inequalities for three upper bounds on the normalized share entropies.
For a connected matroid, put $k=r_Q(\{0\}\cup B)-t$ and suppose $k\ge1$.
Under the rank condition in Section~\ref{sec:threshold}, the bounds
$\alpha$ on $B$ and $\gamma$ on $p$ must satisfy
\[
                      \gamma+(k-1)\alpha\ge 2k-1 .
\]
If contracting $E\setminus B$ leaves rank less than $t$ on $\{0\}\cup B$,
the bound $\beta$ on $E\setminus B$ must also satisfy
$\alpha+\beta\ge3$. For bounds of at least one, these inequalities
suffice in the Shannon region. The proof gives a finite-field realization
under the hypotheses of the theorem.

\paragraph{A star with a common subset in the original port.}
Suppose every minimal qualified set of $\A$ contains a fixed nonempty
set $C$. Choose $a$ in some but not all of these minimal sets and assume
$B=C\cup\{a\}$ is unqualified. Add the pairs $\{p,b\}$ for $b\in B$.
Theorem~\ref{thm:common} determines the full region of individual share
sizes. Each essential participant outside the star can use just one unit
of storage. Here $k=|B|=r_Q(\{0\}\cup B)-1$ and
\[
                         \rho=2-\frac{1}{k+1}.
\]
The leaves and their complement must share at least one unit of mutual
information. This strengthens the general star lower bound by
$1/[k(k+1)]$ for every $k\ge2$ in this family. We give binary examples
and an explicit optimal scheme for each $k$.

\paragraph{Proof strategy and organization.}
Section~\ref{sec:prelim} develops the share-size formulation and proves
a restriction criterion that preserves both ratios. Section~\ref{sec:threshold}
states the rank-threshold theorem and derives its main special cases.
In Section~\ref{sec:lower} we order contractions so that the circuits
needed for the lower bound survive. Section~\ref{sec:upper} constructs
two feasible polymatroids and realizes them by subspaces, extending the
two-scheme constructions for the king and pawns \cite{Metcalf2008} and
for bipartite access structures \cite{Bipartite2012}.
Section~\ref{sec:circuits} treats full stars and circuit families.
Section~\ref{sec:common} proves the individual share-size theorem.
Section~\ref{sec:conclusion} gives a ternary example in which a linear
scheme attains the optimum even though the stronger rank condition fails.

\section{Access structures and share sizes}\label{sec:prelim}

All ground sets are finite. In set arguments we write $XY=X\cup Y$ and
omit braces around singletons when no confusion can arise. For instance,
$0X=\{0\}\cup X$ and $px=\{p,x\}$. We write $(v)_+=\max\{v,0\}$ and
use $\ind{\mathcal E}$ for the indicator of a condition $\mathcal E$.

\subsection{Perfect schemes and Shannon bounds}
An \emph{access structure} on $P$ is an upward-closed family
$\A\subseteq 2^P$ with $\varnothing\notin\A$. Its members are
\emph{qualified}. The other subsets of $P$ are \emph{unqualified}.
The family $\A_{\min}$ of inclusion-minimal qualified sets determines
$\A$. A participant is \emph{essential} if it occurs in some member of
$\A_{\min}$. We allow inessential participants and permit the original
port of an extension to be empty. The structures whose information
ratios we determine are nonempty.

Let $0\notin P$ index the secret and put $N=0P$. A perfect scheme for
$\A$ consists of jointly distributed finite-valued random variables
$(S_i)_{i\in N}$ with $H(S_0)>0$ such that, for $S_X=(S_i)_{i\in X}$,
\begin{equation}\label{eq:access}
 H(S_0\mid S_X)=
 \begin{cases}
  0,&X\in\A,\\
  H(S_0),& X\subseteq P,\ X\notin\A.
 \end{cases}
\end{equation}
The share size of $i\in P$ is $H(S_i)/H(S_0)$. The largest share size
is the information ratio. A scheme of information ratio one is
\emph{ideal}.

A polymatroid on $N$ is a function $h:2^N\to\mathbb R$ satisfying
$h(\varnothing)=0$, monotonicity under inclusion, and submodularity,
\[
              h(X)+h(Y)\ge h(XY)+h(X\cap Y).
\]
These functions form the polymatroidal cone $\Gamma_N$. The entropy
functions $X\mapsto H(S_X)$ form the entropy region $\Gamma_N^*$.
Its closure is the almost-entropic cone, and
$\Gamma_N^*\subseteq\overline{\Gamma_N^*}\subseteq\Gamma_N$.
The second inclusion is strict for $|N|\ge4$ \cite{ZhangYeung1998}.

For a set function $h$ write
\[
 h(X\mid Y)=h(XY)-h(Y),\qquad
 I_h(X;Y\mid Z)=h(XZ)+h(YZ)-h(Z)-h(XYZ).
\]
We omit $Z$ when it is empty. Define the linear subspace
\[
 \Phi_{\A}=\{h:h(0\mid X)=h(0)\ind{X\notin\A}\text{ for all }X\subseteq P\},
\]
and put $K(\A)=\Gamma_N\cap\Phi_{\A}$ and
$K^*(\A)=\Gamma_N^*\cap\Phi_{\A}$. We call $h\in K(\A)$
\emph{normalized} if $h(0)=1$. For a nonempty structure the two ratios are
\begin{equation}\label{eq:ratio}
 \rho_{\A}=\min_{\substack{h\in K(\A)\\ h(0)=1}}\ \max_{i\in P}h(i),
 \qquad
 \rho^*_{\A}=\inf_{\substack{h\in K^*(\A)\\ h(0)>0}}\ 
       \max_{i\in P}\frac{h(i)}{h(0)}.
\end{equation}
The first optimization is homogeneous before normalization and reduces
to a linear program. Its minimum exists since it is feasible and bounded
below. In the second optimization we divide the entropies by $h(0)$
when measuring share sizes. We do not assume that this rescaling
preserves entropicity. Clearly $\rho_{\A}\le\rho^*_{\A}$.

\paragraph{Share-size regions.}
A budget vector $x=(x_i)_{i\in P}\in\mathbb R_{\ge0}^P$ prescribes an
upper bound for each share size. We consider the two upward-closed sets
\begin{align}
 \Sh(\A)&=\{x:\text{some }h\in K(\A)\text{ satisfies }h(0)=1,\
                 h(i)\le x_i\text{ for all }i\in P\},\label{eq:shregion}\\
 \Perf(\A)&=\overline{\{x:\text{some perfect scheme for }\A
               \text{ satisfies }H(S_i)\le x_i H(S_0)\text{ for all }i\in P\}} .
 \label{eq:scheme-region}
\end{align}
The overline in \eqref{eq:scheme-region} denotes closure in budget
space. Since $\Sh(\A)$ is a projection of a polyhedron, it is closed
and contains $\Perf(\A)$. The least $u$ with
$(u,\ldots,u)$ in the respective regions equals $\rho_{\A}$ or
$\rho^*_{\A}$. When participants are grouped into classes, a budget for
a class bounds each of its members. It places no symmetry requirement
on their shares.

\paragraph{Two strengthened Shannon inequalities.}
Suppose $h\in K(\A)$ and $h(0)=1$. If $X\subseteq Y\subseteq P$,
$X\notin\A$ and $Y\in\A$, then
\begin{equation}\label{eq:sm}
                h(Y)=h(0Y)\ge h(0X)=h(X)+1 .
\end{equation}
In particular, submodularity gives $h(i)\ge1$ for every essential $i$.
If $X,Y\in\A$ and $X\cap Y\notin\A$, submodularity for $0X,0Y$ gives
\begin{equation}\label{eq:ss}
          h(X)+h(Y)\ge h(XY)+h(X\cap Y)+1 .
\end{equation}
We refer to \eqref{eq:sm} and \eqref{eq:ss} as strong monotonicity and
strong submodularity.

\subsection{Matroids and their ports}\label{sec:matroids}
We follow Oxley \cite{Oxley2011}. A matroid $Q$ on $E(Q)$ has an
integer-valued polymatroid rank function $r_Q$ satisfying
$r_Q(X)\le |X|$. We write $r(Q)=r_Q(E(Q))$. A set is independent if
its rank equals its cardinality. A basis is a maximal independent set
and a circuit is a minimal dependent set. The closure is
\[
 \cl_Q(X)=\{e\in E(Q):r_Q(Xe)=r_Q(X)\}.
\]
We say that $X$ spans $e$ if $e\in\cl_Q(X)$. A flat equals its closure.
A loop has rank zero, and a coloop belongs to every basis. Two distinct
elements are in the same component precisely when a circuit contains both.
The matroid is connected if it has one component.

Restriction to $T$ is denoted by $Q|T$, deletion by
$Q\setminus T=Q|(E(Q)\setminus T)$, and contraction by $Q/T$, where
\begin{equation}\label{eq:contraction}
       r_{Q/T}(X)=r_Q(XT)-r_Q(T)\qquad (X\subseteq E(Q)\setminus T).
\end{equation}
The direct sum of matroids on disjoint ground sets adds the ranks on
the respective parts. The rank-$t$ truncation $\Tr_t(Q)$ has rank
$\min\{r_Q(X),t\}$ on $X$. The uniform matroid $U_{r,n}$ on $n$ elements
has rank $\min\{r,|X|\}$ on $X$.

Let $Q$ be a matroid on $0E$ with $0$ a nonloop. Its \emph{port} at $0$ is
\begin{equation}\label{eq:port}
 \A=\{X\subseteq E:0\in\cl_Q(X)\}.
\end{equation}
The minimal qualified sets are precisely $D\setminus\{0\}$ for circuits
$D$ through $0$. Thus the essential participants are exactly the elements
other than $0$ in its component $Q_0$. The rank function $r_Q$ belongs to
$K(\A)$ and has $r_Q(0)=1$. Together with \eqref{eq:sm} this proves
$\rho_{\A}=1$ whenever $\A$ is nonempty.

\paragraph{Multilinear representations.}
A $d$-multilinear representation of $Q$ over a field $\F$ consists of
subspaces $V_i$ of a common vector space such that
\begin{equation}\label{eq:multilinear}
 V_X=\sum_{i\in X}V_i,\qquad
 \dim V_X=d\,r_Q(X)\quad (X\subseteq E(Q)).
\end{equation}
Here $d\ge1$ is an integer, and $d=1$ gives an ordinary representation.
More generally, we use subspaces with $\dim V_X=d\,h(X)$ to represent
a multiple of a polymatroid. Over $\F_q$, take a matrix $D_i$ whose rows
span $V_i$, a uniform column vector $Z$ of the appropriate length, and
$S_i=D_i Z$. Stacking the matrices for $i\in X$ gives
\begin{equation}\label{eq:linear-entropy}
           H(S_X)=(\dim V_X)\log q=d\,h(X)\log q .
\end{equation}
If $h\in K(\A)$ with $h(0)=1$, this gives a perfect multilinear scheme.
Independent copies with the same secret entropy in each copy give
rational convex combinations of normalized share-size vectors by
concatenating the secrets and the corresponding shares.

\subsection{Restriction, contraction, and one-element extension}
For $T\subseteq P$ write
$\A|T=\{X\subseteq T:X\in\A\}$. An access structure $\B$ on $P\cup\{p\}$,
where $p\notin 0P$, is a \emph{one-element extension} of $\A$ if
$\B|P=\A$. This definition concerns the access structure. The
extension need not itself be a matroid port.

Restriction preserves feasibility of the retained budgets and cannot
increase either ratio when the restriction is nonempty.
Mart\'i-Farr\'e, Padr\'o, and V\'azquez
\cite[Proposition~3.4]{MartiFarrePadroVazquez2011} showed that deleting
one of two equivalent participants preserves both ratios. We give a
version for individual budgets that reduces several classes at once
and allows inessential participants to be discarded.

\begin{theorem}[Restriction criterion]\label{thm:restriction}
Let $\varnothing\ne T\subseteq P$ and $\A_1=\A|T$.
Suppose $\phi:P\to T\cup\{\bot\}$ fixes every member of $T$, where
$\bot\notin 0P$, and suppose
\begin{equation}\label{eq:map}
 X\in\A\quad\Longleftrightarrow\quad
       \phi(X)\setminus\{\bot\}\in\A_1\qquad(X\subseteq P).
\end{equation}
For $x\in\mathbb R_{\ge0}^P$, put $y_j=\min_{\phi(i)=j}x_i$ for $j\in T$.
Then for $\mathcal R=\Sh$ and for $\mathcal R=\Perf$,
\[
               x\in\mathcal R(\A)\quad\Longleftrightarrow\quad
               y\in\mathcal R(\A_1).
\]
If $\A$ is nonempty, then $\rho_{\A}=\rho_{\A_1}$ and
$\rho^*_{\A}=\rho^*_{\A_1}$.
\end{theorem}

\begin{proof}
For each $j\in T$, retain a participant $i_j$ with $\phi(i_j)=j$
and $x_{i_j}=y_j$. Such a participant exists because $\phi(j)=j$.
By \eqref{eq:map}, relabeling $i_j$ as $j$ identifies the restriction
with $\A_1$. Restriction therefore gives the budgets $y$ for
polymatroids and for perfect schemes.

Conversely, extend $\phi$ by $\phi(0)=0$ and put
$L(X)=\phi(X)\setminus\{\bot\}$.
For a normalized $h_1\in K(\A_1)$ set $h(X)=h_1(L(X))$.
The map $L$ preserves unions and satisfies
$L(X\cap Y)\subseteq L(X)\cap L(Y)$. Monotonicity and submodularity
of $h_1$ therefore give both properties for $h$. The access constraints
follow from \eqref{eq:map}.

For a perfect scheme, give $i$ the share of $\phi(i)$, or a constant if
$\phi(i)=\bot$. The shares of $X$ then convey exactly the information
in the shares of $L(X)$. In both constructions the share size at $i$
is at most $y_{\phi(i)}\le x_i$, with $y_\bot=0$.

The map $x\mapsto y$ takes a minimum over each fixed class and is
continuous. The map $y\mapsto(y_{\phi(i)})_{i\in P}$ is also continuous.
Taking limits in both directions and using upward closure gives the
claim for $\Perf$. Constant budgets give the ratio equalities.
\end{proof}

\begin{example}\label{ex:restriction}
Let $\A_{\min}=\{\{1,2\},\{1,3\}\}$ on $\{1,2,3,4\}$.
On retaining $1,2$, send $3$ to $2$ and $4$ to $\bot$.
The restricted structure is the two-out-of-two threshold structure.
Both regions are given by $x_1\ge1$, $\min\{x_2,x_3\}\ge1$ and
$x_4\ge0$. Thus $\rho_{\A}=\rho^*_{\A}=1$.
\end{example}

For an unqualified $D\subsetneq P$, define the contraction
\[
            \A/D=\{X\subseteq P\setminus D:XD\in\A\}.
\]
If $h\in K(\A)$ and $h(0)=1$, then $g(X)=h(X\mid D)$ is a polymatroid
with $g(0)=1$ and $g(0\mid X)=h(0\mid XD)$. Thus $g\in K(\A/D)$ and
$g(i)\le h(i)$ for each remaining participant. We will use this
budget form of the contraction bound \cite{MartiPadro2010}.

\section{A rank threshold on a selected set}\label{sec:threshold}

Let $\A$ be the port of a matroid $Q$ on $0E$ at a nonloop $0$,
and let $p\notin 0E$. Choose $B\subseteq E$ and an integer $t$ with
$1\le t<r_Q(0B)$. Define $\A_{B,t}$ on $Ep$ by
\begin{equation}\label{eq:rule}
 \begin{aligned}
 X\in\A_{B,t}&\ \Longleftrightarrow\ X\in\A,\\
 pX\in\A_{B,t}&\ \Longleftrightarrow\
       X\in\A\ \text{ or }\ r_Q(X\cap B)\ge t
 \end{aligned}
 \qquad (X\subseteq E).
\end{equation}
Equivalently,
\begin{equation}\label{eq:minrule}
 (\A_{B,t})_{\min}
 =\A_{\min}\cup
 \{pI:I\subseteq B,\ |I|=t,\ r_Q(0I)=t+1\}.
\end{equation}
Indeed, if $X\notin\A$, then $0$ lies outside the closure of every
subset of $X$. The new minimal sets are therefore obtained by adjoining
$p$ to unqualified independent $t$-subsets of $B$.

\subsection{Reduction to the component of the dealer}
Put $F=E\setminus B$ and $H=0B$. Let $Q_0$ be the component of $Q$
containing $0$, and write
\[
      B_0=B\cap E(Q_0),\quad B_1=B\setminus B_0,\qquad
      F_0=F\cap E(Q_0),\quad F_1=F\setminus F_0 .
\]
The participants in $F_1$ affect neither test in \eqref{eq:rule}.
Theorem~\ref{thm:restriction} allows us to discard them or give them
constant shares. We retain their labels as loops. Define
\begin{equation}\label{eq:reduce}
 R= Q_0\oplus\Tr_t(Q|B_1)\oplus U_{0,|F_1|},\qquad f=r_R ,
\end{equation}
where the last summand is on $F_1$. Empty summands may be omitted.
The port is unchanged. The selected rank in the reduced matroid is
\[
 f(X\cap B)=r_{Q_0}(X\cap B_0)+\min\{r_Q(X\cap B_1),t\}.
\]
It reaches $t$ precisely when $r_Q(X\cap B)$ does. Thus we can use $R$
in both tests. In particular, only $t$ units of rank outside the dealer
component can contribute to the threshold.

Put
\begin{align}
 m&=f(H),&
 k&=m-t=r_{Q_0}(0B_0)+\min\{r_Q(B_1),t\}-t,\label{eq:k}\\
 s(Y)&=f(HY)-f(Y) &&(Y\subseteq F).\label{eq:s}
\end{align}
The assumption $t<r_Q(0B)$ ensures $k\ge1$. The number $s(Y)$ is the
rank of $H$ in $R/Y$ and is nonincreasing in $Y$. Our hypothesis is
\begin{equation*}\label{eq:ct}
 f(IY)-f(Y)=\min\{f(I),s(Y)\}
 \quad(Y\subseteq F,\ I\subseteq H,\ f(I)\le t).
 \tag{$\Ct$}
\end{equation*}
In words, contracting $Y$ preserves as much of the rank of each such
$I$ as the remaining rank of $H$ allows. It suffices to check independent
sets $I$ of size at most $t$, since a basis of $I$ still spans $I$ after
contraction. We use $(\Ca)$ for the same condition on all $I\subseteq H$.

Under \eqref{eq:ct}, a failure of $(\Ca)$ requires $t<s(Y)<m$.
Indeed, if $s(Y)\le t$ and $f(I)>t$, an independent $t$-subset of $I$
already has rank $s(Y)$ in $R/Y$. If $s(Y)=m$, submodularity gives
$f(IY)-f(Y)\ge f(I)+s(Y)-m=f(I)$. In particular, when $k=1$ we have
$m=t+1$, so \eqref{eq:ct} implies $(\Ca)$.

\subsection{The share-size region}
For $\alpha,\beta,\gamma\ge0$, write $(\alpha,\beta,\gamma)$ for the
budget vector that assigns $\alpha$ to each member of $B$, $\beta$ to
each member of $F$, and $\gamma$ to $p$. When $F$ is empty its budget
is immaterial. Define
\[
             \eta=\ind{F_0\ne\varnothing},
             \qquad \varepsilon=\ind{s(F)<t}.
\]
If $\varepsilon=1$, then $\eta=1$ since the elements of $F_1$ are loops in $R$.

\begin{theorem}[Selected rank threshold]\label{thm:threshold}
Suppose \eqref{eq:ct} holds. A budget triple belongs to
$\Sh(\A_{B,t})$ if and only if
\begin{align}
     \alpha&\ge1,\qquad \beta\ge\eta,\qquad \gamma\ge1,\label{eq:individual}\\
     \gamma+(k-1)\alpha&\ge 2k-1,\label{eq:tradeoff}\\
     \alpha+\beta&\ge3\qquad\text{if }s(F)<t.\label{eq:extra}
\end{align}
Consequently,
\begin{equation}\label{eq:generalrho}
        \rho_{\A_{B,t}}=2-\frac{1}{\max\{k,1+\varepsilon\}}.
\end{equation}
Suppose further that $R$ is multilinearly representable over a finite
field and that either $s(F)\ge t$ or $(\Ca)$ holds. Then the same
inequalities describe the triples in $\Perf(\A_{B,t})$.
Every rational feasible triple can be met by a perfect multilinear
scheme. In particular, $\rho^*_{\A_{B,t}}=\rho_{\A_{B,t}}$ and the
optimum is attained.
\end{theorem}

The only change to the scalar value $2-1/k$ occurs when $k=1$ and
$s(F)<t$, in which case the value is $3/2$. For larger $k$ the extra
inequality still affects the allocation of shares. For any $\alpha\ge1$,
the smallest feasible budgets on $p$ and $F$ can be met simultaneously,
\[
       \gamma_{\min}=1+(k-1)(2-\alpha)_+,\qquad
       \beta_{\min}=\eta+\varepsilon(2-\alpha)_+ .
\]
In particular, when $\alpha=1$, the new participant needs $k$ units
and the smallest common budget on $F$ is two if $s(F)<t$.

Sections~\ref{sec:lower} and~\ref{sec:upper} prove the theorem.
We first give three consequences.

\subsection{Star extensions}
For any $B\subseteq E$, let $\starA$ be the access structure generated
by $\A$ and the pairs $px$ with $x\in B$. Thus
\begin{equation}\label{eq:star-min}
        (\starA)_{\min}=\A_{\min}\cup\{px:x\in B,\ \{x\}\notin\A\}.
\end{equation}
A loop in $B$ also forms a qualified pair with $p$. To include such leaves,
replace the external summand on $B_1$ in \eqref{eq:reduce} by
$U_{1,|B_1|}$ whenever $B_1\ne\varnothing$. The resulting rank-one
threshold on $B$ gives precisely \eqref{eq:star-min}. Equivalently,
by Theorem~\ref{thm:restriction} we can retain just one external leaf and
make it a coloop before applying the threshold rule.

\begin{corollary}[Stars]\label{cor:star}
Put
\[
             k=r_{Q_0}(0B_0)-1+\ind{B_1\ne\varnothing}
\]
and suppose $k\ge1$. If $F_0$ is a flat of $Q_0$, then
\begin{equation}\label{eq:starvalue}
                  \rho_{\starA}=2-\frac1k.
\end{equation}
For $\alpha,\beta,\gamma\ge1$, the only further constraint on the
Shannon budgets is $\gamma+(k-1)\alpha\ge2k-1$. If $Q_0$ is
multilinearly representable over a finite field, the same tradeoff
holds for the closed region of perfect schemes and
$\rho^*_{\starA}=\rho_{\starA}$.
\end{corollary}

\begin{proof}
No subset of $F_0$ spans $0$ or a member of $B_0$. External leaves are
nonloops in a separate summand. Thus \eqref{eq:ct} holds for $t=1$
and $s(F)\ge1$. The extra summands have representations over any
field, so Theorem~\ref{thm:threshold} applies.
\end{proof}

For this star representation, the exact content of $(\Cm)$ is
\begin{equation}\label{eq:weaker}
             \cl_R(Y)\cap H\in\{\varnothing,H\}\quad(Y\subseteq F).
\end{equation}
Indeed, when $s(Y)\ge1$, each singleton in $H$ must retain rank one.
When $s(Y)=0$, the entire set $H$ is spanned. Hence
Theorem~\ref{thm:threshold} also applies to stars for which $F_0$ is
not flat. Section~\ref{sec:common} examines a family where
\eqref{eq:weaker} itself fails.

\begin{example}\label{ex:star}
Take $Q=U_{3,4}$ on $\{0,1,2,3\}$, $B=\{1,2\}$, and $p=4$.
The minimal qualified sets are $\{1,2,3\}$, $\{1,4\}$ and $\{2,4\}$.
The complement $\{3\}$ is flat and $k=2$. The matroid is binary, so
$\rho=\rho^*=3/2$. A budget of one at participant $3$ suffices along the
entire boundary $\alpha+\gamma=3$ for $1\le\alpha\le2$.
\end{example}

\subsection{Independent sets of fixed size}
Choose $B=E$ and $1\le t<r(Q)$. In this case write $\A_t=\A_{E,t}$.
The new minimal qualified sets are $pI$ for independent $t$-sets
$I\subseteq E$ that do not span $0$.

\begin{corollary}[All participants selected]\label{cor:independent}
Put $k_t=\min\{r(Q)-t,r(Q_0)\}$. The Shannon budgets $\alpha$ on $E$
and $\gamma$ on $p$ are feasible exactly when
\[
      \alpha,\gamma\ge1,\qquad \gamma+(k_t-1)\alpha\ge 2k_t-1 .
\]
Hence $\rho_{\A_t}=2-1/k_t$. The closed perfect-scheme region has the
same description, with $\rho^*_{\A_t}=\rho_{\A_t}$, if
$Q_0\oplus\Tr_t(Q\setminus E(Q_0))$ is multilinearly representable
over a finite field. In particular, this holds if $Q$ is.
\end{corollary}

\begin{proof}
Here $F=\varnothing$, so $s(F)=m\ge t$ and \eqref{eq:ct} holds.
Substituting $B=E$ in \eqref{eq:k} gives $k=k_t$. The last assertion
uses preservation of multilinear representability under truncation,
proved in Section~\ref{sec:linear}.
\end{proof}

\begin{example}\label{ex:rank}
Let $Q=U_{4,5}$ on $\{0,1,2,3,4\}$, $t=2$ and $p=5$.
The original minimal qualified set is $\{1,2,3,4\}$.
The six new ones are $\{i,j,5\}$ for $1\le i<j\le4$.
Here $k_t=2$ and $Q$ is binary. Again $\rho=\rho^*=3/2$.
\end{example}

\subsection{Uniform ports}
\begin{corollary}[Uniform ports]\label{cor:uniform}
Let $Q=U_{r,n+1}$ with $2\le r\le n$, and let $B$ have size $b$.
For $1\le t\le\min\{b,r-1\}$, define
\[
 K=\max\bigl\{\min\{r,b+1\}-t,\ 1+\ind{n-b>r-t}\bigr\}.
\]
Then $\rho_{\A_{B,t}}=\rho^*_{\A_{B,t}}=2-1/K$.
The budget triples for both regions are given by
\eqref{eq:individual}--\eqref{eq:extra} with
$k=\min\{r,b+1\}-t$ and $s(F)=(r-n+b)_+$.
\end{corollary}

\begin{proof}
The matroid is connected and $f(IY)-f(Y)=\min\{|I|,(r-|Y|)_+\}$
for $I\subseteq H$ and $Y\subseteq F$. Moreover,
$s(Y)=\min\{m,(r-|Y|)_+\}$. Thus $(\Ca)$ holds. Since $H$ and $F$
partition the ground set, $s(F)=r-\min\{r,n-b\}$. A Vandermonde
matrix over a sufficiently large finite field represents $Q$.
\end{proof}

When $B=E$, the classes $E$ and $\{p\}$ have minimal count pairs
$(t,1)$ and $(r,0)$. The two-budget tradeoff also follows from
Farr\`as et al.~\cite{Bipartite2012}. Put $k=r-t$. As in their
Corollary~1, contracting $t-1$ original participants gives the pairs
$(1,1)$ and $(k+1,0)$. For $k\ge2$, the sum bound in the proof of
their Theorem~4 gives $\gamma+(k-1)\alpha\ge2k-1$. For $k=1$ this is
just $\gamma\ge1$. The schemes in their Theorem~5 give the pairs
$(\alpha,\gamma)=(1,k)$ and $(2,1)$ for the original structure.
A proper subset $B$ introduces a third budget and can force
$\alpha+\beta\ge3$, as the following example shows.

\begin{example}\label{ex:selected}
Take eight original participants, of whom four are selected. Any five
original participants qualify, and $p$ can also recover the secret with
two selected participants. Here $(r,n,b,t)=(5,8,4,2)$, so $k=3$ and
$s(F)=1$. The two nontrivial inequalities are
\[
                  2\alpha+\gamma\ge5,\qquad \alpha+\beta\ge3.
\]
The optimal information ratio is $5/3$. If the selected participants
have budget one, the other four need a common budget of two and $p$
needs three.
\end{example}

The smallest example in which \eqref{eq:extra} changes the ratio has
$(r,n,b,t)=(2,3,1,1)$. The three original participants form a triangle
and $p$ adds a pendant edge. Here $k=1$, but $\alpha+\beta\ge3$ raises
the optimum to $3/2$. This graph also gives the general lower bound
in Section~\ref{sec:four}.

\section{Lower bounds for the rank threshold}\label{sec:lower}

The bound involving $p$ holds for every extension in \eqref{eq:rule},
without the rank condition \eqref{eq:ct}. Its proof reduces the threshold
to a star by contracting $t-1$ selected participants. The second bound
comes from a different contraction with four remaining participants.

\subsection{A chain of unqualified sets}
\begin{lemma}\label{lem:chain}
Let $\G$ be an access structure on $P$. Suppose $p$ and
$U=\{u_0,\ldots,u_{k-1}\}\subseteq P\setminus\{p\}$ are unqualified,
$k\ge1$, and $pu$ qualifies for every $u\in U$. Put
$S_j=\{u_0,\ldots,u_j\}$. For every normalized $h\in K(\G)$,
\begin{equation}\label{eq:base-chain}
 h(U)+1\le h(pU)\le h(p)+\sum_{u\in U}h(u)-(k-1).
\end{equation}
Suppose in addition that for each $1\le j<k$ there exists
$W_j\subseteq P\setminus\{p\}$ such that
\[
            S_{j-1}W_j\notin\G,\qquad S_jW_j\in\G.
\]
Then
\begin{equation}\label{eq:chain}
                h(p)+\sum_{j=1}^{k-1}h(u_j)\ge2k-1 .
\end{equation}
\end{lemma}
\begin{proof}
The first inequality in \eqref{eq:base-chain} is strong monotonicity.
For $j\ge1$, the qualified sets $pS_{j-1}$ and $pu_j$ meet in the
unqualified singleton $p$. By \eqref{eq:ss},
\[
 h(u_j\mid pS_{j-1})\le h(u_j\mid p)-1\le h(u_j)-1 .
\]
Sum over $j$ and use $h(pu_0)\le h(p)+h(u_0)$ to get the upper bound.

When the sets $W_j$ exist, submodularity and \eqref{eq:sm} also give
\[
       h(u_j\mid S_{j-1})\ge h(u_j\mid S_{j-1}W_j)\ge1 .
\]
Thus $h(U)\ge h(u_0)+k-1$. Substitution into \eqref{eq:base-chain}
cancels $h(u_0)$ and gives \eqref{eq:chain}. This includes $k=1$,
when the sums over $j$ are empty.
\end{proof}

\subsection{Finding the witnesses by contraction}
\begin{figure}[htbp]
\centering
\begin{tikzpicture}[
    line width=0.65pt, font=\small,
    vertex/.style={circle,fill,inner sep=1.3pt},
    edge label/.style={font=\footnotesize,inner sep=1.3pt}]
    \begin{scope}
      \coordinate (a) at (0,0.72);
      \coordinate (b) at (0,-0.72);
      \coordinate (c) at (-1.15,0);
      \coordinate (d) at (1.15,0);
      \draw (a) -- node[edge label,above left] {\(0\)} (c)
      -- (b) -- (d) -- (a) -- (b);
      \node[vertex,label=above:\(a\)] at (a) {};
      \node[vertex,label=below:\(b\)] at (b) {};
      \node[vertex,label=left:\(c\)] at (c) {};
      \node[vertex,label=right:\(d\)] at (d) {};
      \node at (0,-1.49) {Original graph};
    \end{scope}
    \begin{scope}[xshift=4.35cm]
      \coordinate (v) at (0,0);
      \coordinate (c) at (-1.20,0);
      \coordinate (d) at (1.20,0);
      \draw (c) to[bend left=47] node[edge label,above] {\(0\)} (v)
      to[bend left=47] node[edge label,above] {\(ad\)} (d);
      \draw (c) to[bend right=47] node[edge label,below] {\(bc\)} (v)
      to[bend right=47] node[edge label,below] {\(bd\)} (d);
      \node[vertex] at (v) {};
      \node[above=12pt] at (v) {\(a{=}b\)};
      \node[vertex,label=left:\(c\)] at (c) {};
      \node[vertex,label=right:\(d\)] at (d) {};
      \node at (0,-1.49) {Contract \(ab\) first};
    \end{scope}
    \begin{scope}[xshift=8.70cm]
      \coordinate (v) at (0,0.70);
      \coordinate (b) at (1.12,-0.35);
      \coordinate (c) at (-1.12,-0.35);
      \draw (v) to[bend left=49] node[edge label,above right] {\(bd\)} (b);
      \draw[line width=1.2pt,draw=teal]
      (c) -- node[edge label,above left] {\(0\)} (v)
      -- node[edge label,below left] {\(ab\)} (b)
      -- node[edge label,below] {\(bc\)} (c);
      \node[vertex,label=above:{\(a{=}d\)}] at (v) {};
      \node[vertex,label=right:\(b\)] at (b) {};
      \node[vertex,label=left:\(c\)] at (c) {};
      \node at (0,-1.49) {Contract \(ad\) first};
    \end{scope}
  \end{tikzpicture}
\caption{The order in Lemma~\ref{lem:ordering}. For the cycle matroid of
two triangles sharing $ab$, let $0=ac$ and $U=\{ab,ad\}$. Contracting
$ab$ separates $0$ and $ad$ into different components of the matroid.
Contracting $ad$ preserves the highlighted circuit through $0$ and $ab$.}
\label{fig:order}
\end{figure}
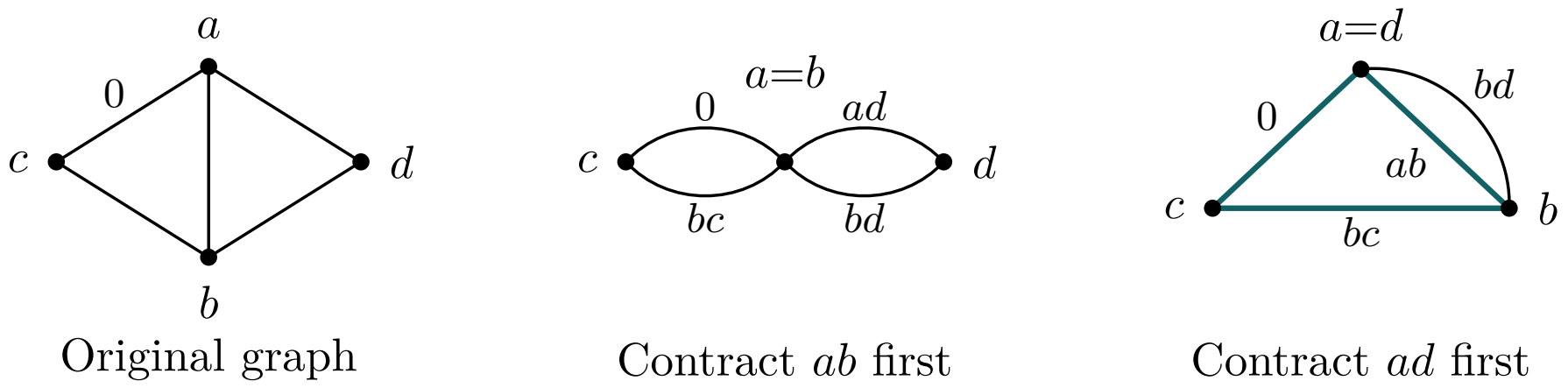

\begin{figure}[htbp]
\centering
\begin{tikzpicture}[
    line width=0.65pt, font=\small,
    vertex/.style={circle,fill,inner sep=1.3pt},
    edge label/.style={font=\footnotesize,inner sep=1.6pt},
    dealer/.style={densely dashed}]
    \begin{scope}
      \coordinate (s) at (0,0);
      \coordinate (a) at (0,1.32);
      \coordinate (b) at (1.32,1.32);
      \coordinate (t) at (1.32,0);
      \draw (s) -- node[edge label,left] {\(1\)} (a)
      -- node[edge label,above] {\(2\)} (b)
      -- node[edge label,right] {\(3\)} (t);
      \draw[dealer] (s) -- node[edge label,below] {\(0\)} (t);
      \node[vertex,label=below left:\(s\)] at (s) {};
      \node[vertex,label=above left:\(a\)] at (a) {};
      \node[vertex,label=above right:\(b\)] at (b) {};
      \node[vertex,label=below right:\(t\)] at (t) {};
    \end{scope}
    \draw[->] (2.05,0.64) -- node[above,font=\small] {contract \(1\)} (3.90,0.64);
    \begin{scope}[xshift=4.62cm]
      \coordinate (v) at (0,0);
      \coordinate (b) at (0.90,1.32);
      \coordinate (t) at (1.80,0);
      \draw (v) -- node[edge label,above left] {\(2\)} (b)
      -- node[edge label,above right] {\(3\)} (t);
      \draw[dealer] (v) -- node[edge label,below] {\(0\)} (t);
      \node[vertex,label=below left:{\(s{=}a\)}] at (v) {};
      \node[vertex,label=above:\(b\)] at (b) {};
      \node[vertex,label=below right:\(t\)] at (t) {};
    \end{scope}
  \end{tikzpicture}
\caption{A witness in Lemma~\ref{lem:witness}. Contracting $S=\{1\}$
leaves the circuit $\{0,2,3\}$. For $u=2$ the witness is $W=\{3\}$.
The set $\{1,3\}$ is unqualified and $\{1,2,3\}$ qualifies.}
\label{fig:witness}
\end{figure}
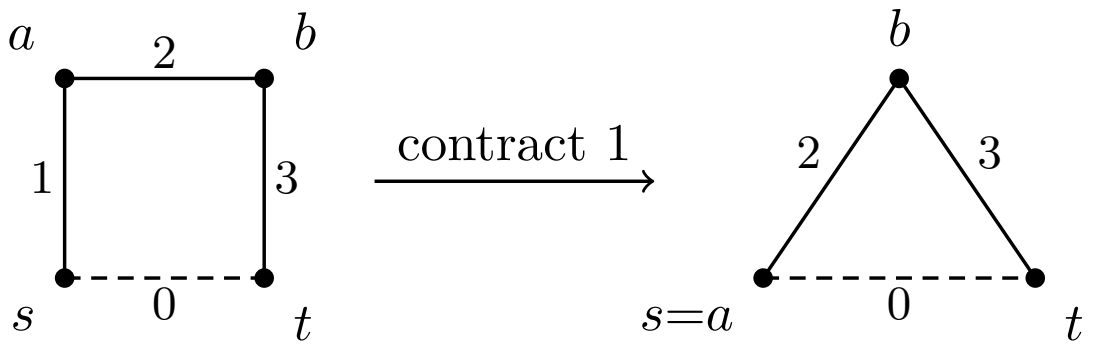

The next two lemmas explain how a matroid supplies the sets $W_j$.
Figure~\ref{fig:order} shows how an unfortunate choice of the first
element can disconnect a matroid. Figure~\ref{fig:witness} illustrates
how to read a witness from a circuit after contraction.

\begin{lemma}[Ordering lemma]\label{lem:ordering}
Let $M$ be connected on $0E$ and suppose $0U$ is independent for
$U\subseteq E$. There is an ordering of $U$ such that each element of
$U$ lies on a common circuit with $0$ after all its predecessors have
been contracted.
\end{lemma}
\begin{proof}
Extend $0U$ to a basis $T$ of $M$. The fundamental graph $G$ of $M$
with respect to $T$ is the bipartite graph with parts $T$ and
$E(M)\setminus T$, in which $b\in T$ is adjacent to $x\notin T$ if
$(T\setminus\{b\})\cup\{x\}$ is a basis. Equivalently, the unique circuit
in $Tx$ contains $b$. Since $M$ is connected, so is $G$
\cite[Proposition~4.3.2]{Oxley2011}.
For $S\subseteq T$ and $X\subseteq E(M)\setminus S$, the set $X$
is a basis of $M/S$ exactly when $XS$ is a basis of $M$. The basis
exchange test therefore identifies
$G\setminus S$ as the fundamental graph of $M/S$ with respect to
$T\setminus S$.

Order $U$ by nonincreasing distance from $0$ in $G$, breaking ties
arbitrarily. When we reach $u$, every internal vertex of a shortest
path from $0$ to $u$ has distance strictly less than that of $u$.
The path survives deletion of all predecessors. Its edges join elements
in common fundamental circuits of the contracted matroid. Thus $0$ and
$u$ lie in the same component and hence in a common circuit.
\end{proof}

\begin{lemma}[Circuit witnesses]\label{lem:witness}
Let $\A$ be the port of $M$ at $0$. If a circuit $D$ of $M/S$
contains $0$ and $u$, where $S\subseteq E(M)\setminus\{0,u\}$, then
$W=D\setminus\{0,u\}$ satisfies
\[
                          SW\notin\A,\qquad SWu\in\A .
\]
\end{lemma}
\begin{proof}
In $M/S$, the set $W0$ is independent and $Wu$ spans $0$.
By \eqref{eq:contraction}, the rank increment of $0$ over $X$ in
$M/S$ is its increment over $SX$ in $M$. Use $X=W$ and $X=Wu$.
\end{proof}

\subsection{The inequality involving the new participant}
Let $h\in K(\A_{B,t})$ be normalized. A basis of $R|H$ through $0$
contains at least $t$ other elements. Any $t$ of these, together with
$p$, form a minimal qualified set by \eqref{eq:minrule}. Hence the
budgets at $p$ and on $B$ are at least one. Every member of $F_0$ is
essential in the original port and remains so in the extension. This
proves \eqref{eq:individual}.

Choose a basis of $R|H$ containing $0$ and order the remaining $m-1$
elements as follows. First list those in $B_1$. Their number is at most
$t$ by \eqref{eq:reduce}. Then list those in $B_0$ in the order supplied
by Lemma~\ref{lem:ordering} in $Q_0$. Let $D$ consist of the first $t-1$
elements of the combined list and let $u_0,\ldots,u_{k-1}$ be the rest,
with $U$ their set. Independence of $0DU$ gives
\[
       DU\notin\A,\qquad f(D)=t-1,\qquad f(Du)=t\quad(u\in U).
\]
In $\A_{B,t}/D$ the sets $p$ and $U$ are unqualified, but every $pu$
qualifies.

For $1\le j<k$, the set $DS_{j-1}$ contains at least the first $t$
elements of the list, including every listed element of $B_1$.
Thus $u_j\in B_0$ and the contracted elements in $Q_0$ are precisely
its predecessors there. Lemma~\ref{lem:ordering} gives a circuit of
$R/(DS_{j-1})$ containing
$0$ and $u_j$. Lemma~\ref{lem:witness} supplies a set $W_j$ with
$DS_{j-1}W_j\notin\A$ and $DS_jW_j\in\A$. These qualifications are
unchanged in the extension because neither set contains $p$.
Apply \eqref{eq:chain} to $g=h(\cdot\mid D)$ to obtain
\[
     2k-1\le g(p)+\sum_{j=1}^{k-1}g(u_j)
          \le h(p)+\sum_{j=1}^{k-1}h(u_j)
          \le\gamma+(k-1)\alpha .
\]
This proves \eqref{eq:tradeoff}. In particular, the scalar lower bound
$2-1/k$ holds without \eqref{eq:ct}.

\subsection{The additional constraint on the original participants}\label{sec:four}
Assume \eqref{eq:ct} and $s(F)<t$. We obtain a triangle with a pendant
edge by contracting and restricting. Its minimal qualified sets are
$by,bz,yz,bp$, with $b\in B$ and $y,z\in F$.

Choose an inclusion-minimal $Y\subseteq F$ with $s(Y)<t$. Removing one
element raises $s$ by at most one. Hence $s(Y)=t-1$ and
$s(Y\setminus\{y\})=t$ for each $y\in Y$. In particular $Y$ is independent,
since removing a redundant element leaves $s$ unchanged.
Let $L$ be a basis of $(R/H)|Y$. Then
\[
               |Y|-|L|=f(Y)-f(HY)+m=k+1\ge2.
\]
Choose distinct $y,z\in Y\setminus L$ and put $Y'=Y\setminus\{y,z\}$.
The set $Y'$ still spans $Y$ in $R/H$, so $f(HY')=f(HY)$.
Independence gives $f(Y')=f(Y)-2$ and therefore $s(Y')=t+1$.

By \eqref{eq:ct}, $0$ is a nonloop of $R/Y'$. Extend it to a basis
$0Tb$ of $(R/Y')|H$, with $|T|=t-1$ and $b\in B\setminus T$.
Contract $D=TY'$ in the access structure and retain $b,y,z,p$.
\begin{enumerate}
\item Independence of $0Tb$ modulo $Y'$ makes both $D$ and $Db$
unqualified.
\item Modulo $Y'\cup\{y\}$ or $Y'\cup\{z\}$, the rank of $H$ is $t$.
Both $T0$ and $Tb$ retain rank $t$ by \eqref{eq:ct}. Thus $y,z$ are
unqualified singletons after contraction, while $by,bz$ qualify.
\item Modulo $Y$ the rank of $H$ is $t-1$. By \eqref{eq:ct}, $T$ has
that rank, so $yz$ qualifies.
\item Since $f(T)=t-1$ and $f(Tb)=t$, the pair $bp$ qualifies
but $p,py,pz$ do not.
\end{enumerate}
Thus the minimal qualified sets are $by,bz,yz,bp$.

Write $g=h(\cdot\mid D)$ for the contracted rank. By submodularity
and strong monotonicity,
$g(y\mid p)\ge g(y\mid pz)\ge1$ and $g(b\mid py)\ge1$.
Strong submodularity for $by$ and $bp$ now yields
\[
\begin{aligned}
 2g(b)+g(y)+g(p)
 &\ge g(by)+g(bp)\\
 &\ge g(byp)+g(b)+1\\
 &\ge g(p)+g(b)+3 .
\end{aligned}
\]
Consequently $\alpha+\beta\ge h(b)+h(y)\ge g(b)+g(y)\ge3$.
This proves \eqref{eq:extra}.

\section{Matching constructions and multilinear schemes}\label{sec:upper}

We prove sufficiency in Theorem~\ref{thm:threshold} by constructing
two normalized feasible polymatroids. The first keeps each selected
share within one unit. The second keeps the new share within one unit.
Their respective upper bounds are
\begin{equation}\label{eq:endpoints}
\begin{array}{c@{\qquad}cccc}
\toprule
  & B & F_0 & F_1 & p\\
\midrule
 h_1 & 1&1+\varepsilon&0&k\\
 h_2 & 2&1&0&1\\
\bottomrule
\end{array}
\end{equation}
The extra unit on $F_0$ in the first row is needed precisely when the
four-participant bound of Section~\ref{sec:lower} applies.

\subsection{Two facts about polymatroids}
\begin{lemma}\label{lem:min}
Let $g$ and $u$ be polymatroids on the same ground set. If $g-u$
is nondecreasing and $c\ge0$, then $\min\{g,u+c\}$ is a polymatroid.
\end{lemma}
\begin{proof}
Normalization and monotonicity are immediate. If the minimum on $X,Y$
uses the same function, its submodularity proves the desired inequality.
In the mixed case use
\[
 g(X)-g(X\cap Y)\ge u(X)-u(X\cap Y)\ge u(XY)-u(Y).
\]
Adding $g(X\cap Y)+u(Y)+c$ to both sides gives the claim.
\end{proof}

Taking $u=0$ recovers ordinary truncation \cite{Kochol1996}.

\begin{lemma}\label{lem:increment}
Let $q$ be a set function on $Np$, where $p\notin N$. Suppose
$q|N$ and the contraction $(q/p)(X)=q(pX)-q(p)$ are polymatroids.
If $\delta(X)=q(pX)-q(X)$ is nonnegative and nonincreasing on
$2^N$, then $q$ is a polymatroid.
\end{lemma}
\begin{proof}
The only remaining monotonicity tests add $p$. For submodularity with
$p$ in just one of the two sets, add $\delta(Y)\ge\delta(XY)$ to the
submodularity inequality for $X,Y\subseteq N$.
\end{proof}

\subsection{The construction with unit budgets on the selected set}
For $X\subseteq 0E$, let $I=X\cap H$ and $Y=X\cap F$. Write
\[
       x=f(I),\qquad y=f(Y),\qquad u=f(HY)-m .
\]
The quantities $x,y,u$ depend on $X$. In particular, $u$ is the rank
of $Y$ in $R/H$ and $s(Y)=m+u-y$. We use the functions
\begin{align}
       w(X)&=\min\{y,u+k\},\label{eq:w}\\
       z(X)&=\min\{f(X),y+t\}
              =\min\{y+\min(x,t),m+u\}.\label{eq:z}
\end{align}
To verify the second expression for $z$, first suppose $x\le t$.
Condition~\eqref{eq:ct} gives $f(X)=y+\min\{x,s(Y)\}$.
If $x>t$, take an independent $t$-subset of $I$. Its rank modulo $Y$
is $\min\{t,s(Y)\}$, so
$\min\{f(X)-y,t\}=\min\{t,s(Y)\}$. This proves \eqref{eq:z} in both cases.

The difference $y-u$ is nondecreasing in $X$, since contraction can only
decrease rank increments. Lemma~\ref{lem:min} applies to \eqref{eq:w}.
It also applies to the second expression in \eqref{eq:z}, with
$g=y+\min\{x,t\}$, since $g-u=(y-u)+\min\{x,t\}$ is nondecreasing.
Thus $w$ and $z$ are polymatroids.

Define $h_1$ on $0Ep$ by
\begin{equation}\label{eq:h1}
\begin{array}{c@{\quad}cc}
\toprule
                  & h_1(X) & h_1(pX)\\
\midrule
 s(F)\ge t & f(X) & k+u+\min\{x,t\}\\
 s(F)<t    & f(X)+w(X) & k+u+z(X)\\
\bottomrule
\end{array}
\end{equation}
In each row $h_1(p)=k$, and both the restriction to $0E$ and the
contraction by $p$ are polymatroids. We claim that in either row
\begin{equation}\label{eq:h1delta}
 h_1(pX)-h_1(X)=
 \max\bigl\{0,\min\{s(Y)-t,\ f(HX)-f(X)\}\bigr\}.
\end{equation}
When $s(F)\ge t$, we have $s(Y)\ge t$, $w(X)=y$ and
$z(X)=y+\min\{x,t\}$. Thus in both rows the increment equals
$k+u-w(X)+z(X)-f(X)$. If $s(Y)<t$, then $w(X)=k+u$ and
$f(X)\le m+u<y+t$, so the increment is zero.
If $s(Y)\ge t$, it equals
\[
           s(Y)-t+\min\{0,y+t-f(X)\}
           =\min\{s(Y)-t,f(HX)-f(X)\}.
\]
This proves \eqref{eq:h1delta}. Each entry of the inner minimum is
nonincreasing in $X$, so Lemma~\ref{lem:increment} applies.

It remains to check the access constraints. For $X\subseteq E$ the
dealer increment without $p$ is $f(0X)-f(X)$, since $w$ depends only
on $Y$. With $p$ the dealer increment is $z(0X)-z(X)$ in both rows.
If $x<t$, then $f(X)\le y+t-1$ and $f(0X)\le y+t$, so this increment
again equals $f(0X)-f(X)$. If $x\ge t$, the second expression in
\eqref{eq:z} makes the increment zero. Thus $h_1(0)=1$,
$h_1\in K(\A_{B,t})$, and \eqref{eq:h1} gives the first row of
\eqref{eq:endpoints}.

\subsection{The construction with a unit budget at the new participant}
We use the union operation of Farr\`as, Ribes-Gonz\'alez, and Ricci
\cite[Proposition~7.6]{FarrasRibesGonzalezRicci2016}. A set spans the
dealer in a normalized polymatroid $q$ if $q(0\mid X)=0$. This includes
every set containing $0$.

\begin{lemma}[Union of access structures]\label{lem:or}
For $i=1,2$, let $q_i\in K(\G_i)$ be normalized on $0P$.
Define, for all $X\subseteq 0P$,
\[
 (q_1\vee q_2)(X)=q_1(X)+q_2(X)
       -\ind{q_1(0\mid X)=q_2(0\mid X)=0}.
\]
Then $q_1\vee q_2$ is normalized and belongs to $K(\G_1\cup\G_2)$.
Its singleton ranks on $P$ are at most the sums of the two singleton
ranks. If $dq_1,dq_2$ have subspace representations over the same
field, then so does $d(q_1\vee q_2)$.
\end{lemma}

\begin{proof}
For monotonicity the only possible loss occurs when the indicator
changes from zero to one. In at least one summand the larger set spans
the dealer and the smaller one does not, so the rank increases by at
least one. For submodularity a loss can occur only when both sets span
the dealer in both summands but their intersection fails to do so in
one of them. Strong submodularity in that summand supplies the missing
unit. These arguments also apply to sets containing $0$ by adjoining
$0$ in the corresponding rank inequalities. The dealer increment of
the displayed function is one exactly when neither summand spans $0$.

For the representation, let $V_0^{(1)},V_0^{(2)}$ be the two dealer
spaces and choose an isomorphism $L:V_0^{(1)}\to V_0^{(2)}$.
In the direct sum of the ambient spaces take the quotient by
\[
                  \{(v,-Lv):v\in V_0^{(1)}\}.
\]
Assign to each element the image of the direct sum of its two spaces.
In each summand the span of $X$ either contains its entire dealer space
or meets it trivially, since the normalized dealer increment is zero
or one. The quotient therefore lowers the dimension by $d$ exactly for
sets spanning the dealer in both summands.
\end{proof}

Extend $f$ to $\tf$ by making $p$ a loop. Let $g$ be the rank function
\begin{equation}\label{eq:g}
   g(X)=\min\bigl\{t+1,\min\{f(X\cap B),t\}+|X\cap\{0,p\}|\bigr\}.
\end{equation}
It is obtained by truncating $R|B$ to rank $t$, adjoining the free
matroid on $\{0,p\}$ by direct sum, and truncating the sum to rank
$t+1$. All members of $F$ are loops in $g$. For $X\subseteq E$,
\[
          g(0\mid X)=1,\qquad g(0\mid pX)=\ind{f(X\cap B)<t}.
\]
Thus the port of $g$ consists of the sets containing $p$ and meeting
the rank threshold. By \eqref{eq:rule} and Lemma~\ref{lem:or},
\[
                         h_2=\tf\vee g\in K(\A_{B,t}).
\]
It has $h_2(0)=h_2(p)=1$, $h_2(b)=2f(b)$ on $B$, and $h_2(e)=f(e)$
on $F$, as recorded in \eqref{eq:endpoints}.

\subsection{Filling the budget region}\label{sec:mixtures}
Suppose \eqref{eq:individual}--\eqref{eq:extra} hold. Take
$\theta=(2-\alpha)_+\in[0,1]$. The normalized polymatroid
\[
                       h=\theta h_1+(1-\theta)h_2
\]
is feasible for $\A_{B,t}$. By \eqref{eq:endpoints}, its three budgets
are at most
\begin{equation}\label{eq:mix}
              2-\theta,\qquad \eta+\varepsilon\theta,\qquad
              1+(k-1)\theta .
\end{equation}
The first is at most $\alpha$. If $\varepsilon=1$, the second is at
most $\beta$ by \eqref{eq:individual} and \eqref{eq:extra}. Otherwise
it is just $\eta$. The last is at most $\gamma$ by \eqref{eq:individual}
and \eqref{eq:tradeoff}. This proves the Shannon region claim.

A common budget $v$ must satisfy $kv\ge2k-1$ and, when
$\varepsilon=1$, also $2v\ge3$. These conditions suffice.
Thus \eqref{eq:generalrho} follows. Unless $k=\varepsilon=1$,
the optimum uses the normalized combination $(h_1+(k-1)h_2)/k$.
In the exceptional case it uses $(h_1+h_2)/2$.

\subsection{Finite-field realizations}\label{sec:linear}
Suppose that $R$ has a $d$-multilinear representation over a finite
field. The following standard observation will let us choose all
required subspaces over a common finite extension.

\begin{lemma}[Simultaneous choices of subspaces]\label{lem:generic}
For a finite collection of subspaces $U_i$ of an $n$-dimensional
space over a finite field, there is, over a finite extension, a linear
map to an $l$-dimensional space whose rank on every $U_i$ equals
$\min\{l,\dim U_i\}$. Also, for finite collections $U_i$ and $L_j$
in two spaces of dimension $n$, one may choose a single isomorphism
$\phi$ between the ambient spaces so that
\[
       \dim(\phi U_i+L_j)=\min\{n,\dim U_i+\dim L_j\}
                         \quad\text{for all }i,j .
\]
\end{lemma}
\begin{proof}
For each individual requirement, some matrix achieves the required
rank, as one sees by extending bases. A suitable maximal minor is
therefore a nonzero polynomial in the matrix entries. For the second
claim include the determinant among the polynomials. Their product
is nonzero and has a nonzero value somewhere over the infinite
algebraic closure. The coordinates of this point generate a finite
extension of the original field.
\end{proof}

Applying the lemma to all subset spans with target dimension $dt$
represents $d\,r_{\Tr_t(M)}$ whenever $M$ is $d$-multilinearly
representable. This is the truncation property used in
\eqref{eq:reduce} and \eqref{eq:g}, also a consequence of
\cite[Theorem~2]{ChanGrantKern2009}. Thus $dh_2$ has a subspace
representation by Lemma~\ref{lem:or}. We turn to $dh_1$.

Write $V_i$ for the subspaces representing $df$, and put $V=V_{0E}$
and $A=V_H$. For the rest of this subsection let
$\nu(U)=\dim(U)/d$. For $Y\subseteq F$ put $J_Y=A\cap V_Y$. In the
notation of \eqref{eq:w}--\eqref{eq:z},
\begin{equation}\label{eq:intersection}
             \nu(A)=m,\qquad \ell=\nu(J_Y)=y-u=m-s(Y).
\end{equation}

\paragraph{Case 1. Suppose $s(F)\ge t$.}
We seek a subspace $W\subseteq A$ with $\nu(W)=k$, containing $J_F$,
such that
\begin{equation}\label{eq:projection}
              \nu((V_I+W)/W)=\min\{f(I),t\}\qquad(I\subseteq H).
\end{equation}
By \eqref{eq:ct}, modulo $J_F$ the span $V_I$ retains its full dimension
whenever $f(I)\le t$. Each larger-rank set contains an independent
$t$-subset. Use Lemma~\ref{lem:generic} to project $A/J_F$ onto a space
of dimension $dt$ and let $W$ be the kernel of the composite map on
$A$. This gives \eqref{eq:projection}.

Give $p$ the space $W$ and keep the old spaces. Since
$V_Y\cap A=J_Y\subseteq J_F\subseteq W$, the image of $V_Y$ modulo
$W$ has normalized dimension $u$ and meets $A/W$ trivially. Thus
\[
               \nu(W+V_X)=k+u+\min\{x,t\},
\]
as required by the first row of \eqref{eq:h1}.

\paragraph{Case 2. Suppose $s(F)<t$ and $(\Ca)$ holds.}
Here $J_F$ is too large to fit inside $W$. We use the second unit of
storage allowed on $F_0$ to represent each such participant twice,
once after projection and once in the original space.

Choose $T\subseteq A$ with $\nu(T)=t$ so that
$\nu(J_Y\cap T)=(\ell-k)_+$ simultaneously for all $Y\subseteq F$.
For example, take the kernel of a map from $A$ to a $dk$-dimensional
space given by Lemma~\ref{lem:generic}, including $A$ itself among
the subspaces tested. In $(V/T)\oplus V$ assign to each $e\in F$ the
space $((V_e+T)/T)\oplus V_e$. Write
\[
       L_Y=((V_Y+T)/T)\oplus V_Y,\qquad
       A'=(A/T)\oplus T,\qquad W'=(A/T)\oplus\{0\}.
\]
The first summand of $L_Y$ has normalized dimension
$y-(\ell-k)_+=\min\{y,u+k\}=w(X)$. Moreover,
\[
 L_Y\cap A'=((J_Y+T)/T)\oplus(J_Y\cap T),
 \qquad \nu(L_Y\cap A')=\ell.
\]
Choose one isomorphism $\phi:A\to A'$ by Lemma~\ref{lem:generic},
using all $V_I$, $I\subseteq H$, and all intersections of $A'$ with
$L_Y$ and $L_Y+W'$. Assign $\phi V_i$ to $i\in H$ and $W'$ to $p$.
For $X=IY$ the rank without $p$ is
\begin{equation}\label{eq:joint}
      \nu(L_Y+\phi V_I)=w(X)+y+\min\{x,m-\ell\}
                        =w(X)+f(X).
\end{equation}
The last equality is exactly where we use $(\Ca)$ for sets of rank
greater than $t$.

After adding $W'$, the first summand of $L_Y+W'$ has normalized
dimension $k+u$ and the second is $V_Y$. Since
$(L_Y+W')\cap A'=(A/T)\oplus(J_Y\cap T)$, its normalized dimension
is $k+(\ell-k)_+=\max\{k,\ell\}$. The same isomorphism gives
\[
 \begin{aligned}
   \nu(L_Y+W'+\phi V_I)
   &= k+u+y+\min\{x,t,m-\ell\}\\
   &= k+u+z(X),
 \end{aligned}
\]
which proves the second row of \eqref{eq:h1}.

\paragraph{Completion of the proof of Theorem~\ref{thm:threshold}.}
All fields used in the two constructions embed in a common finite
extension. Extending scalars preserves ranks. Equation~\eqref{eq:linear-entropy}
now gives two perfect schemes with the same secret entropy. If
$\theta=j/l$ is rational, take $j$ independent copies of the first
scheme and $l-j$ of the second. Their concatenation realizes the
mixture in Section~\ref{sec:mixtures}. Every rational feasible triple
is therefore met. Approximating the mixing coefficient gives the
whole closed region, and both optimal mixtures are rational.
\hfill$\square$

\Needspace{13\baselineskip}
\section{Stars on all participants and circuit families}\label{sec:circuits}

When every original participant is a leaf, the parameter $k$ depends
only on the rank of the dealer component and whether any participant
lies outside it. For access structures generated by circuits, we can
compute $k$ directly from the matroid on the participants.

\begin{corollary}[Full star]\label{cor:full}
Let $\A$ be the port of $Q$ on $0E$ at a nonloop $0$. Define
\[
     \widehat{\A}=\A\cup\{pX:\varnothing\ne X\subseteq E\},\qquad
     k=r(Q_0)-1+\ind{E\setminus E(Q_0)\ne\varnothing}.
\]
Assume $k\ge1$. The Shannon region for the budgets $\alpha$ on $E$
and $\gamma$ on $p$ is given by
\[
       \alpha,\gamma\ge1,\qquad \gamma+(k-1)\alpha\ge2k-1.
\]
Consequently $\rho_{\widehat{\A}}=2-1/k$. If $Q_0$ is multilinearly
representable over a finite field, the same inequalities describe
the closed region of perfect schemes and
$\rho^*_{\widehat{\A}}=\rho_{\widehat{\A}}$.
\end{corollary}
\begin{proof}
Take $B=E$ in Corollary~\ref{cor:star}. Since $Q_0$ is connected
and contains a nonloop, it is loopless. Thus $F_0=\varnothing$ is flat
in $Q_0$.
\end{proof}

If $k=0$ and $E\ne\varnothing$, then $Q=Q_0$ has rank one.
Every original singleton qualifies, so $p$ is inessential.
Giving the secret to each original participant and a constant to $p$
shows that both regions are given by $\alpha\ge1$, $\gamma\ge0$.
Both ratios equal one. If $E=\varnothing$, the extension is empty
and we assign it no information ratio.

The following application uses a free coextension to turn dependence
in a matroid into qualification in a port. Recall that the dual of a
matroid $M$ on $E$ has rank
$r_{M^*}(X)=|X|-r(M)+r_M(E\setminus X)$. The free extension $N$
of $M$ by $e$ restricts to $M$ on $E$ and satisfies
$r_N(Xe)=\min\{r_M(X)+1,r(M)\}$ for $X\subseteq E$.
The free coextension of $M$ by $e$ is the dual of the free extension
of $M^*$ by $e$.

\begin{corollary}[Circuits and a star]\label{cor:matroid}
Let $M$ be a loopless matroid of rank $r\ge1$ on $E$, with $c$
coloops and circuit family $\mathcal C(M)$. On $Ep$ define
\[
        \A(M)_{\min}=\mathcal C(M)\cup\{px:x\in E\}.
\]
Then, for $k=r-c+\min\{c,1\}$,
\[
                     \rho_{\A(M)}=2-\frac1k.
\]
If $M$ is multilinearly representable over a finite field, a multilinear
scheme attains the optimum and $\rho^*_{\A(M)}=\rho_{\A(M)}$.
\end{corollary}

\begin{proof}
Let $Q$ be the free coextension of $M$ by $0$. From the dual rank
formula, for $X\subseteq E$,
\[
      r_Q(X)=\min\{|X|,r_M(X)+1\},\qquad r_Q(0X)=r_M(X)+1.
\]
Thus $X$ spans $0$ in $Q$ if and only if $X$ is dependent in $M$.
The minimal qualified sets of the port are the circuits of $M$.
They all have size at least two, so adjoining the full star gives
precisely $\A(M)$.

Let $D_0$ be the set of coloops of $M$. The circuits of $Q$ through $0$
are exactly the sets $0C$ with $C\in\mathcal C(M)$. Hence
\[
          E(Q_0)=\{0\}\cup(E\setminus D_0),\qquad r(Q_0)=r-c+1.
\]
Substitution in Corollary~\ref{cor:full} gives the claimed $k$,
including $k=1$ when $M$ is free.

\Needspace{11\baselineskip}
It remains to show that $d$-multilinear representability passes from
$M$ to $Q$. First it passes to the dual. Choose a full row rank
matrix $D$ whose block of $d$ columns at each element spans its
representing space, using zero columns for loops. Take a matrix $G$
whose rows form a basis of $\ker D$ in the same coordinates. The rank
of the blocks $G_X$ is the dimension of the projection of $\ker D$
onto the coordinates of $X$. Its kernel consists of the vectors
supported on $E\setminus X$. Thus
\[
 \operatorname{rank}G_X
 =d(|E|-r)-d\bigl(|E\setminus X|-r_M(E\setminus X)\bigr)
 =d\,r_{M^*}(X).
\]
Now $Q^*=\Tr_{r(M^*)}(M^*\oplus U_{1,1})$, where the new element is
$0$. By Lemma~\ref{lem:generic}, this truncation preserves a
$d$-multilinear representation over a finite extension. Dualizing
again and restricting to $Q_0$ proves the claim by
Corollary~\ref{cor:full}.
\end{proof}

\Needspace{11\baselineskip}
\begin{corollary}[Disjoint circuits]\label{cor:psi}
Let $P=\{p\}\sqcup A_1\sqcup\cdots\sqcup A_m\sqcup T$, with
$|A_i|=s_i\ge2$ and $|T|=l$. Define $\B$ by
\[
        \B_{\min}=\{A_1,\ldots,A_m\}\cup\{py:y\in P\setminus\{p\}\}.
\]
For $d=\sum_{i=1}^m(s_i-1)+\ind{l\ge1}\ge1$, we have
\[
                     \rho_{\B}=\rho^*_{\B}=2-\frac1d .
\]
Moreover, the exact tradeoff between the common budget $\alpha$ on
the leaves and the budget $\gamma$ at $p$ is
$\alpha,\gamma\ge1$ and $\gamma+(d-1)\alpha\ge2d-1$.
\end{corollary}
\begin{proof}
On the parts $A_i$ and $T$, respectively, take
\[
          M=\left(\bigoplus_{i=1}^m U_{s_i-1,s_i}\right)\oplus U_{l,l}.
\]
Its only circuits are the $A_i$. It is binary, has rank
$\sum_i(s_i-1)+l$, and has $l$ coloops. Corollaries~\ref{cor:full}
and~\ref{cor:matroid} give the result.
\end{proof}

For one circuit of size $s$ and no other leaves, $d=s-1$, which
gives \eqref{eq:kingintro}. With no circuits and at least one leaf,
the star is ideal. When every $s_i=2$ and $m\ge1$, the $m$ triangles
through $p$ form the friendship graph $F_m$. The optimal ratio is
$2-1/m$ for $l=0$ and $2-1/(m+1)$ for every $l\ge1$.
The cases $l=0,1$ recover the values of Bagherpour, Janbaz, and
Zaghian \cite{BagherpourJanbazZaghian2019}. By
Theorem~\ref{thm:restriction}, all pendant leaves can use the same
share, so further pendant edges do not change the two-class tradeoff.

\Needspace{23\baselineskip}
\section{Stars when all original minimal sets share a subset}\label{sec:common}

We now consider a situation excluded by \eqref{eq:weaker}. The
complement of the leaf set spans one of the leaves but does not span
the dealer. We show that this dependence can force the total size of
the shares at $p$ and the leaves to increase by one unit. In this family
we can allow a different budget for every leaf.

\begin{theorem}[Individual share sizes]\label{thm:common}
Let $\A$ be the port of $Q$ on $0E$ at a nonloop $0$.
Suppose a nonempty set $C$ is contained in every member of $\A_{\min}$,
and $a\in E\setminus C$ occurs in some but not all members of $\A_{\min}$.
Assume that $B=C\cup\{a\}$ is unqualified. Put $F=E\setminus B$,
$k=|B|$, and add the pairs $pb$, $b\in B$, to obtain $\starA$.

Write $x_i$ for the budget at $i\in E$ and $\gamma$ for the budget at
$p$. A nonnegative vector $(x,\gamma)$ belongs to $\Sh(\starA)$
if and only if
\begin{equation}\label{eq:common}
 \begin{gathered}
 x_i\ge1\quad(i\in E(Q_0)\setminus\{0\}),\qquad \gamma\ge1,\\
 \sum_{b\in B}(2-x_b)_+\le\min\{k-1,\gamma-1\}.
 \end{gathered}
\end{equation}
Thus increasing any budget on $F$ above one cannot reduce the required
budgets on $B$ or at $p$. In particular,
\begin{equation}\label{eq:nonflat}
                       \rho_{\starA}=2-\frac1{k+1}.
\end{equation}
If $Q_0$ is multilinearly representable over a finite field, the same
conditions describe $\Perf(\starA)$.
Every rational feasible vector can then be met by a multilinear scheme,
and $\rho^*_{\starA}=\rho_{\starA}$ with the optimum attained.
\end{theorem}

\paragraph{Why the star parameter is still $k$.}
Choose $D\subseteq F$ such that $BD$ is minimal qualified.
As a proper subset of the circuit $0BD$, the set $B$ is independent.
It does not span $0$, so $0B$ is independent. Every leaf belongs to
$Q_0$ and the parameter of Corollary~\ref{cor:star} is $|B|=k$.
The lower bound $2-1/k$ from Section~\ref{sec:lower} therefore applies.

To locate the failure of \eqref{eq:weaker}, observe that $CF$ qualifies
because some minimal qualified set omits $a$. The circuit $0BD$ then
implies $a\in\cl_Q(CF)$. On the other hand, no $c\in C$ belongs to
$\cl_Q(Fa(C\setminus\{c\}))$, since adjoining $c$ makes the set
qualified. Hence $C$ is independent modulo $Fa$ and
\[
 r_Q(Fa)+|C|=r_Q(FaC)=r_Q(FC)\le r_Q(F)+|C|.
\]
Thus $F$ spans $a$. It cannot span $0$, because it contains no member
of $C$. Removing the inessential participants outside $Q_0$ has no
effect on either assertion.

\subsection{The additional unit of mutual information}
Let $h\in K(\starA)$ be normalized. The original essential participants
remain essential, and so is $p$. This proves the first line of
\eqref{eq:common}. We next show that
\begin{equation}\label{eq:bjoint}
                h(B\mid F)\ge k,\qquad I_h(B;F)\ge1 .
\end{equation}
The set $pF$ is unqualified, whereas $pFa$ qualifies. It follows that
$h(a\mid F)\ge h(a\mid pF)\ge1$. For each $c\in C$ the set
$BF\setminus\{c\}$ is unqualified, since every original minimal
qualified set requires $c$. Thus $h(c\mid BF\setminus\{c\})\ge1$.
In the chain rule for $h(B\mid F)$, take $a$ first and then the members
of $C$ in any order. Submodularity proves the first inequality.

For the second inequality, the two qualified sets $BD$ and $CF$ meet
in $CD$, which is unqualified by minimality of $BD$. The chain rule and \eqref{eq:ss} give
\begin{align*}
 I_h(B;F)
   &= I_h(C;F)+I_h(a;D\mid C)+I_h(a;F\setminus D\mid CD)\\
   &\ge I_h(a;F\setminus D\mid CD)\\
   &= h(BD)+h(CF)-h(CD)-h(BF)\ge1.
\end{align*}
Adding the two inequalities of \eqref{eq:bjoint}
gives $h(B)\ge k+1$. Apply \eqref{eq:base-chain} with $U=B$ to get
\begin{equation}\label{eq:all-leaves}
                h(p)+\sum_{b\in B}h(b)\ge h(B)+k\ge2k+1 .
\end{equation}
This already gives the lower bound in \eqref{eq:nonflat}.

For every proper subset $J\subsetneq B$, take $u_0\in B\setminus J$
and order the elements of $J$ after $u_0$. For the prefixes $S_j$ of
this list, put $W_j=BD\setminus S_j$. Then $S_jW_j=BD$ qualifies,
whereas $S_{j-1}W_j=BD\setminus\{u_j\}$ is unqualified by minimality.
Thus Lemma~\ref{lem:chain} gives
\[
                 h(p)+\sum_{b\in J}h(b)\ge 2|J|+1 .
\]
By \eqref{eq:all-leaves} this also holds for $J=B$.
Choose $J=\{b\in B:x_b<2\}$ to obtain
$\sum_b(2-x_b)_+\le\gamma-1$. Every leaf is essential, so if $J$ is
proper the sum is at most $k-1$. If $J=B$, use
$\sum_b x_b\ge\sum_b h(b)\ge h(B)\ge k+1$.
This proves necessity of \eqref{eq:common} without imposing any bound
on the shares in $F$.

\subsection{Reducing the upper bound to finitely many assignments}
By Theorem~\ref{thm:restriction}, we may assign zero shares outside
$Q_0$ among the original participants. For each proper subset
$J\subsetneq B$, it suffices to realize the bounds
\begin{equation}\label{eq:profiles}
\begin{array}{c@{\quad}cccc}
\toprule
 &J&B\setminus J&F&p\\
\midrule
\text{Share size at most}&1&2&1&1+|J|\\
\bottomrule
\end{array}
\end{equation}
Indeed, set $v_b=(2-x_b)_+$. By \eqref{eq:common},
\[
       0\le v_b\le1,\qquad \sum_{b\in B}v_b\le k-1.
\]
The vertices of this polytope are the indicators of the proper subsets
of $B$. A point with two fractional coordinates admits small opposite
perturbations of those coordinates. With a single fractional coordinate,
the integral upper bound on the sum cannot be tight, so this coordinate
can be perturbed in either direction. Thus every vertex is integral,
and each feasible zero-one vector is a vertex.

Express $v$ as a convex combination of these indicators and use the same
coefficients in \eqref{eq:profiles}. The average bounds are $2-v_b\le x_b$
at $b$ and $1+\sum_b v_b\le\gamma$ at $p$. For rational budgets, one
can choose rational coefficients, since the vertices and the point are
rational. Polymatroids admit arbitrary convex combinations. For schemes,
independent copies realize rational combinations and limits give the
closed region.

\subsection{Constructions for a proper subset of leaves}
Only one proper subset of $B$ contains all of $C$, namely $C$ itself.
The other subsets admit the same construction. In what follows let
$f=r_Q$, with components outside $Q_0$ replaced by loops, and put
$H=0B$.

\paragraph{Case 1. The set $J$ omits some $c\in C$.}
Here $FJ$ is unqualified in the original port. Put $L=B\setminus J$.
For $X\subseteq 0E$ define
\begin{align}
       v(X)&=f(X\cap(0F))+|X\cap J|+2|X\cap L|,\nonumber\\
       q(X)&=\min\{f(X)+1,v(X)\},\label{eq:mask}\\
       q(pX)&=f(XJ0)+\ind{X\cap H\ne\varnothing}.\nonumber
\end{align}
We check that $q$ is a normalized feasible polymatroid. Every marginal
of $v$ dominates the corresponding marginal of $f$, by submodularity
on $0F$ and the unit bound on the marginals of $f$ on $B$.
Thus Lemma~\ref{lem:min} applies to $q|0E$. The contraction $q/p$ is
the sum of a contraction rank, extended by loops on $J0$, and a
rank-one function on $H$.

Write $\delta(X)=\min\{1,v(X)-f(X)\}$. The increment of $p$ is
\[
       q(pX)-q(X)=f(XJ0)-f(X)+\ind{X\cap H\ne\varnothing}-\delta(X).
\]
It is nonnegative since $\delta$ vanishes on subsets of $F$ and is
at most one elsewhere. The first difference is nonincreasing, as is
$-\delta(X)$. We need only check the step from $X\subseteq F$ to $Xe$
with $e\in H$. For $e\in L$, we have $\delta(Xe)=1$. For $e\in J0$
with $f(Xe)=f(X)+1$, the first difference drops by one. Otherwise
$e\in J0$ and $f(Xe)=f(X)$. Since $F$ is unqualified, $X$ cannot
span $0$, so $e\in J$. Then $v(Xe)=f(X)+1$ and $\delta(Xe)=1$.
In every case the increment of $p$ is nonincreasing.
Lemma~\ref{lem:increment} proves the claim about $q$.

If $X\subseteq E$ meets $L$, then $q(X)=f(X)+1$ and
$q(0X)=f(0X)+1$. If $X$ misses $L$, then $X\subseteq FJ$ and both
terms in the minimum in \eqref{eq:mask} increase by one on adjoining $0$.
With $p$ present, the dealer increment is one exactly when $X$ misses
$B$. These are the required access constraints. Finally $q(0)=1$,
$q(p)=f(J0)=|J|+1$, and the remaining budgets follow directly from
\eqref{eq:mask}.

\paragraph{A multilinear scheme for Case 1.}
Take the ideal scheme for the original port induced by a
$d$-multilinear representation of $Q_0$ over $\F_q$. Write $S$ for
its secret and $R_i$ for its shares, all in $\F_q^d$, using zero
vectors for discarded participants. Choose an independent uniform
$Z\in\F_q^d$ and put $T=S+Z$. Distribute
\[
\begin{array}{c@{\qquad}cccc}
\toprule
\text{Recipient} & p & i\in J & i\in L & i\in F\\
\midrule
\text{Share} & (Z,R_J) & R_i+T & (R_i,T) & R_i\\
\bottomrule
\end{array}
\]
With any leaf, $p$ obtains $T$ directly or by subtracting $R_i$.
The secret is $T-Z$. The group $pF$ sees only $Z$ and $R_{FJ}$,
which jointly reveal nothing about $S$ since $FJ$ is unqualified.
Without $p$, a group meeting $L$ can recover its original shares and
$T$. The pad $T$ is independent of the secret and all original shares.
A group missing both $p$ and $L$ observes a function of $R_{FJ}$ and
$T$ and hence learns nothing. The dimensions of the shares meet
\eqref{eq:profiles}.

\paragraph{Case 2. The set $J$ equals $C$.}
After discarding participants outside $Q_0$, the complement of $C$ among
the original participants is flat. Indeed, $Fa$ spans neither $0$ nor any
$c\in C$, as shown at the beginning of this section. Since $0C$ is
independent, the star with leaves $C$ has parameter $|C|$.
The first row of \eqref{eq:endpoints} for this star gives a unit budget
on every original participant and budget $|C|$ on $p$. Use
Lemma~\ref{lem:or} to take its union with the two-out-of-two scheme
on $p,a$, giving constant shares to everyone else in that scheme.
Only $p$ and $a$ incur an extra unit. This proves \eqref{eq:profiles}
also for $J=C$, in both the Shannon and multilinear settings.

\paragraph{Completion of the proof of Theorem~\ref{thm:common}.}
The constructions realize all the assignments in \eqref{eq:profiles}.
For the scalar optimum, take equal weights on $J=\varnothing$ and
the $k$ sets $J=B\setminus\{b\}$, $b\in B$. The resulting budget is
$(2k+1)/(k+1)$ at each leaf and at $p$, and one on $F$.
This meets \eqref{eq:all-leaves}. In the representable case we use
a common field extension and one independent copy for each of the
$k+1$ assignments. \hfill$\square$

\subsection{Comparing the two star tradeoffs}\label{sec:comparison}
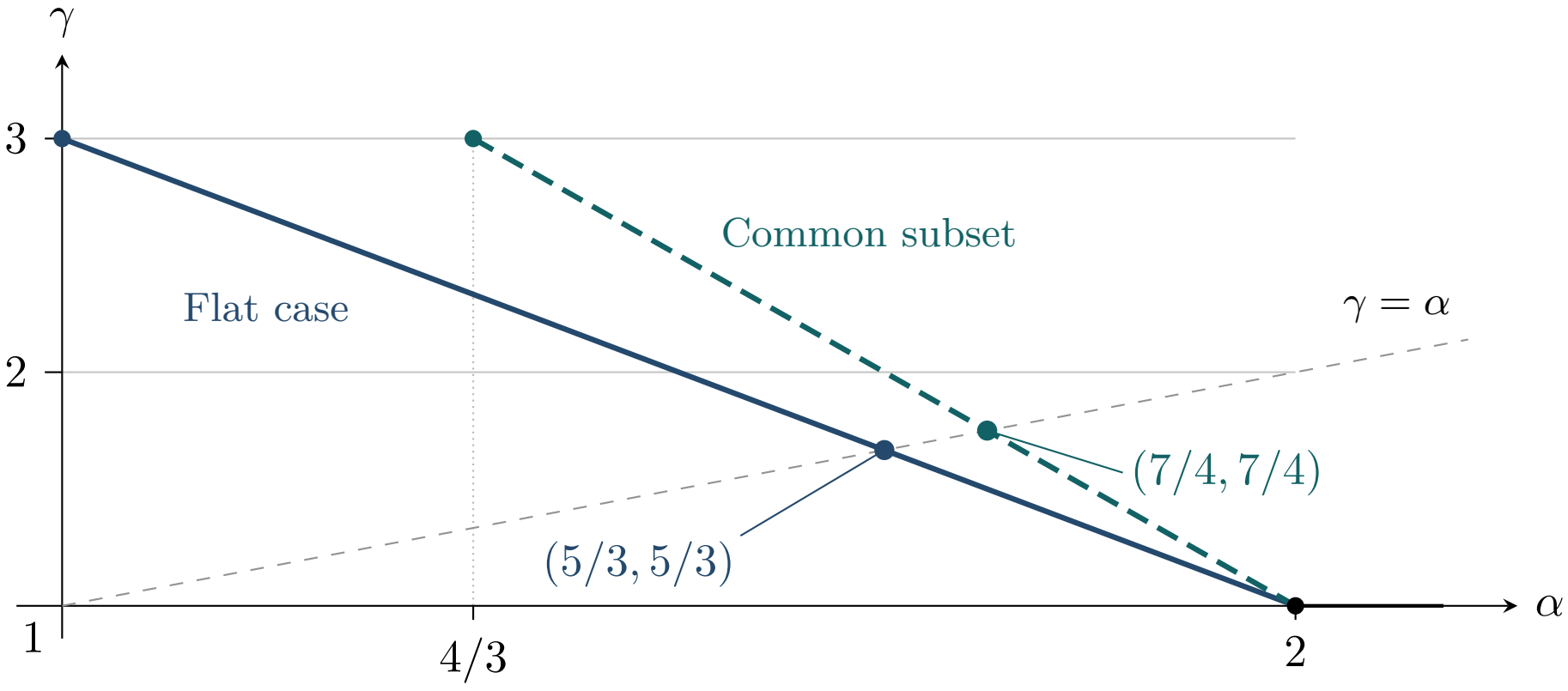
\begin{figure}[htbp]
\centering
\begin{tikzpicture}[x=9.5cm,y=1.8cm,>=stealth,font=\small]
  % The plotted coordinates are alpha - 1 and gamma - 1.
  \draw[gray!45] (0,2)--(1,2) (0,1)--(1,1);
  \draw[gray!55,densely dotted] (1/3,0)--(1/3,2);
  \draw[->] (-.037,0)--(1.18,0) node[right] {$\alpha$};
  \draw[->] (0,-.14)--(0,2.36) node[above] {$\gamma$};
  \node[below left] at (0,0) {$1$};
  \foreach \yy/\lab in {1/2,2/3}
     {\draw (0,\yy)--(-.014,\yy) node[left] {$\lab$};}
  \draw (1/3,0)--(1/3,-.06) node[below] {$4/3$};
  \draw (1,0)--(1,-.06) node[below] {$2$};
  \draw[gray!85,dashed] (0,0)--(1.14,1.14)
    node[above left,text=black,font=\footnotesize] {$\gamma=\alpha$};
  \draw[blueink,very thick] (0,2)--(1,0);
  \draw[teal,very thick,dash pattern=on 5pt off 2.5pt] (1/3,2)--(1,0);
  \draw[black,thick] (1,0)--(1.12,0);
  \fill[blueink] (0,2) circle (1.9pt);
  \fill[teal] (1/3,2) circle (1.9pt);
  \fill (1,0) circle (1.9pt);
  \fill[blueink] (2/3,2/3) circle (2.2pt);
  \fill[teal] (.75,.75) circle (2.2pt);
  \draw[blueink,thin] (2/3,2/3)--(.55,.30)
    node[below left,inner sep=1pt] {$(5/3,5/3)$};
  \draw[teal,thin] (.75,.75)--(.86,.57)
    node[right,inner sep=1.5pt] {$(7/4,7/4)$};
  \node[blueink,anchor=east,font=\footnotesize] at (.247,1.28)
    {Flat case};
  \node[teal,anchor=west,font=\footnotesize] at (.52,1.60)
    {Common subset};
\end{tikzpicture}
\caption{Minimum budget $\gamma$ at $p$ as a function of the common
leaf budget $\alpha$ for $k=3$. In both families a unit budget suffices
outside the star. The diagonal intersections give the optimal common
budgets.}
\label{fig:tradeoffs}
\end{figure}

Give each essential participant in $F$ a unit budget and impose a
common budget $\alpha$ on the $k$ leaves in Theorem~\ref{thm:common}.
Condition \eqref{eq:common} becomes
\[
           \alpha\ge 1+\frac1k,\qquad
           \gamma\ge 1+k(2-\alpha)_+ .
\]
Even an arbitrarily large share at $p$ cannot lower the common leaf
budget below $1+1/k$. For the same parameter $k$ under the flat
hypothesis of Corollary~\ref{cor:star}, the constraints are
$\alpha\ge1$ and $\gamma\ge1+(k-1)(2-\alpha)_+$.
Figure~\ref{fig:tradeoffs} compares the two boundaries.

\subsection{A binary family for every \texorpdfstring{$k\ge2$}{k at least 2}}
Let $C=\{b_1,\ldots,b_{k-1}\}$, $B=C\cup\{a\}$ and $F=\{c,d\}$.
Consider the access structure
\begin{equation}\label{eq:binary}
       (\starA)_{\min}=\{Cc,Cad\}\cup\{pb:b\in B\}.
\end{equation}
To see that the original port is binary, let $S,A,R_1,\ldots,R_{k-1}$
be independent uniform bits. Assign the linear forms
\begin{equation}\label{eq:binaryforms}
 0\mapsto S,\quad a\mapsto A,\quad b_i\mapsto R_i,\quad
 c\mapsto S+\sum_i R_i,\quad d\mapsto S+\sum_i R_i+A .
\end{equation}
A binary linear combination that equals $S$ must use exactly one of
$c,d$ and all the $b_i$. Using $d$ also requires $a$. Hence the original
minimal qualified sets are $Cc$ and $Cad$. Every old participant is
essential, so the matroid is connected. Theorem~\ref{thm:common} yields
\[
          \rho_{\starA}=\rho^*_{\starA}=2-\frac1{k+1}
                   =2-\frac1k+\frac{1}{k(k+1)} .
\]
Thus the lower bound for arbitrary stars is strict for every $k\ge2$
within this family.

\paragraph{An explicit optimal scheme.}
We can implement the optimum with three types of shares over $\F_4$,
independently of $k$. Use the forms \eqref{eq:binaryforms} with independent
uniform inputs over $\F_4$. Take an independent uniform $Z$ and set $T=S+Z$.
Choose nonzero $\lambda_1,\ldots,\lambda_{k-1}$ with
$\sum_i\lambda_i=1$. For odd $k-1$ take all ones. For even $k-1$
take $\omega,\omega^2$ and fill the remaining positions with ones,
where $\omega^2+\omega+1=0$.

\Needspace{17\baselineskip}
\begin{table}[!ht]
\centering
\caption{Shares for \eqref{eq:binary}. In every copy $c$ and $d$ receive
the forms in \eqref{eq:binaryforms}. Different copies use independent
secrets and randomness.}
\label{tab:binary}
\renewcommand{\arraystretch}{1.2}
\begin{tabular}{@{}ccccc@{}}
\toprule
Type & $a$ & $b_i$ & $p$ & Number of copies\\
\midrule
I   & $A+T$ & $(R_i,T)$ & $(A,Z)$ & $1$\\
II  & $(A,T)$ & $R_i$ & $\bigl((R_i+\lambda_i S)_{i=1}^{k-1},Z\bigr)$ & $1$\\
III & $(A,T)$ & $(R_i,T)$ & $Z$ & $k-1$\\
\bottomrule
\end{tabular}
\end{table}

Types I and III in Table~\ref{tab:binary} are the construction of
Case~1 with $J=\{a\}$ and $J=\varnothing$, respectively. In Type II,
$p$ recovers $S$ with $a$ using $T-Z$, and with $b_i$ by subtracting
$R_i$ and dividing by $\lambda_i$. The tuple
$(R_i+\lambda_i S)_i$ is jointly uniform and independent of $S$.
Its sum is the share of $c$. The share of $d$ adds only the independent
symbol $A$ to the view of $p,c$. Thus $p,c,d$ together learn nothing
about $S$. Without $p$ the only extra symbol is the independent pad
$T$, so the original access constraints hold.

In terms of \eqref{eq:profiles}, Table~\ref{tab:binary} uses
$J=\{a\}$ and $J=C$ once each and $J=\varnothing$ in $k-1$ copies.
For $k>2$ this differs from the mixture in the proof of
Theorem~\ref{thm:common}. Each leaf receives one symbol in exactly one
copy and two in every other copy. Thus each leaf receives $2k+1$
symbols and $p$ receives $2+k+(k-1)=2k+1$. The secret and the shares
of $c$ and $d$ each have $k+1$ symbols.
Restriction of scalars from $\F_4$ to $\F_2$ gives a binary multilinear
scheme with the same ratio.

\Needspace{13\baselineskip}
\begin{example}[Five participants]\label{ex:five}
For $k=2$ put $b=b_1$. The minimal qualified sets are
$\{b,c\}$, $\{a,b,d\}$, $\{p,a\}$ and $\{p,b\}$. The value $5/3$ for
this access structure appears in the four-minimal-set classification
of Mart\'i-Farr\'e, Padr\'o, and V\'azquez \cite[Table~3]{MartiFarrePadroVazquez2011}.
Ordering the minimal sets as $abd,bc,pa,pb$ gives the hexadecimal
incidence labels $5,\mathrm{B},2,1,\mathrm{C}$ for $a,b,c,d,p$, hence
the entry $125\mathrm{BC}$ in their notation. Here the lower bound takes
the short form
\[
 h(ab\mid cd)\ge2,\qquad I_h(ab;cd)\ge I_h(a;c\mid bd)\ge1 .
\]
Consequently $h(ab)\ge3$ and $h(p)+h(a)+h(b)\ge5$.
The individual constraints in \eqref{eq:common} describe how these
three shares can vary while the other two have budget one.
\end{example}

\Needspace{16\baselineskip}
\section{A ternary example and open questions}\label{sec:conclusion}
When $s(F)<t$, we use $(\Ca)$ in \eqref{eq:joint} to recover the
ranks of sets that omit $p$. The following example shows that linear schemes can attain both
budget triples in \eqref{eq:endpoints} even when $(\Ca)$ fails.

\begin{example}[Attainment without the stronger rank condition]\label{ex:ternary}
Let $B=\{b_1,b_2\}$, $F=\{f_1,f_2,f_3\}$ and $t=1$. Represent
$f_1,f_2,f_3$ by the standard basis of $\F_3^3$ and $H=0B$ by
\[
 v_0=(1,1,1),\qquad v_{b_1}=(1,1,2),\qquad v_{b_2}=(1,2,1).
\]
Each element of $H$ forms a circuit with $F$, so the matroid is
connected and $R=Q$. The three vectors indexed by $H$ form a basis,
and no proper subset of $F$ spans any of them. Thus $(\Cm)$ holds
with $m=3$, $k=2$ and $s(F)=0$. Contracting $f_3$ makes $0$ and
$b_1$ parallel while $H$ retains rank two, so $(\Ca)$ fails.

Nevertheless, the Shannon and closed perfect-scheme regions for
$\A_{B,1}$ coincide in the three-budget formulation. Both are given by
\begin{equation}\label{eq:ternary-region}
 \alpha,\beta,\gamma\ge1,\qquad \alpha+\beta\ge3,\qquad
 \alpha+\gamma\ge3.
\end{equation}
In particular, a linear scheme over $\F_3$ attains
$\rho^*_{\A_{B,1}}=\rho_{\A_{B,1}}=3/2$.
\end{example}

\begin{proof}
Theorem~\ref{thm:threshold} gives the Shannon region. We construct
schemes over $\F_3$ for the two budget triples $(1,2,2)$ and $(2,1,1)$.

For $(1,2,2)$, embed $\F_3^3$ as $A=\langle e_1,e_2,e_3\rangle$
in $\F_3^5$. Keep $V_i=\langle v_i\rangle$ for $i\in H$ and put
$V_p=W=\langle e_2,e_3\rangle$. For $i=1,2,3$, assign
$V_{f_i}=\langle w_i,z_i\rangle$, where
\[
 \begin{array}{c@{\qquad}c@{\qquad}c}
 \toprule
 i & w_i & z_i\\
 \midrule
 1 & e_2-e_3 & e_1+e_4\\
 2 & e_2     & e_1+e_5\\
 3 & e_3     & e_1+e_4+e_5\\
 \bottomrule
 \end{array}
\]
We verify that these spaces represent $h_1$ in \eqref{eq:h1}.
For $Y\subseteq F$, set $y=|Y|$ and $L_Y=\sum_{i\in Y}V_i$.
Any two of the $w_i$ span $W$, any two of the $z_i$ are independent
modulo $A$, and $z_1+z_2-z_3=e_1$. Hence
\[
 \dim L_Y=y+\min\{y,2\},\qquad
 L_Y\cap A=
 \begin{cases}
  \{0\} & y=0,\\
  \langle w_i\rangle & Y=\{f_i\},\\
  W & y=2,\\
  A & y=3.
 \end{cases}
\]

For $I\subseteq H$, compare $L_Y\cap A$ with the original span of
$Y$ in $A$. When $y=1$, only the line for $f_1$ changes. Since
\[
 e_1=2(v_{b_1}+v_{b_2}),\qquad e_2-e_3=v_{b_2}-v_{b_1},
\]
the two lines have the same support in the basis indexed by $H$.
They therefore meet $V_I$ in the same dimension. When $y=2$, neither
the original coordinate plane nor $W$ contains any of the three lines
indexed by $H$. Adding $V_I$ increases either plane's dimension by one
if $I\ne\varnothing$. For $y=0,3$ the two spans coincide. Thus
\[
 \dim(L_Y+V_I)=\dim L_Y+f(IY)-y=f(IY)+\min\{y,2\}.
\]
For $y\le2$, $L_Y+W$ has dimension $2+y$ and meets $A$ in $W$.
For $y=3$, $L_Y$ is the whole space. It follows that
\[
 \dim(L_Y+W+V_I)=2+\min\{f(IY),y+1\}.
\]
These are exactly the two ranks in the second row of \eqref{eq:h1},
since $u=0$. Equation~\eqref{eq:linear-entropy} gives the first scheme.

For $(2,1,1)$, start with the original linear scheme on $\F_3^3$
with secret $S$. Give $p$ an independent uniform symbol $Z\in\F_3$
and append $S-Z$ to the share of each member of $B$. Without $p$,
the added symbol is independent of the secret and all original shares.
With $p$, a group meeting $B$ recovers $S$, and a group missing $B$
only adds the independent symbol $Z$ to its original shares.

As in Section~\ref{sec:mixtures}, rational mixtures of these schemes
meet every rational triple in \eqref{eq:ternary-region}. Taking limits
gives the closed region. One independent copy of each scheme gives
three symbols per participant for a two-symbol secret.
\end{proof}

\paragraph{Attainment for general rank thresholds.}
Suppose $R$ is multilinearly representable over a finite field,
$s(F)<t$, and \eqref{eq:ct} holds. Does every such extension admit
a perfect scheme attaining the Shannon information ratio in
\eqref{eq:generalrho}? For $k=1$, \eqref{eq:ct} already implies
$(\Ca)$. Example~\ref{ex:ternary} gives an affirmative answer in one
case with $k=2$ in which $(\Ca)$ fails.

\paragraph{Stars beyond the two classes.}
For an arbitrary star, define $k$ as in Corollary~\ref{cor:star}
without assuming that $F_0$ is flat. Suppose $k\ge1$. Which
dependencies between the leaves and their complement force
$\rho_{\starA}>2-1/k$? Section~\ref{sec:comparison} shows that the
same $k$ can give equality or strict inequality. Can one characterize
equality directly from the original port and the choice of leaves?

\section*{Acknowledgment}
The authors used ChatGPT (OpenAI) to review related work, check proofs,
write verification code, and revise the exposition throughout the paper.
In Example~\ref{ex:ternary} of Section~\ref{sec:conclusion}, ChatGPT
helped develop the linear schemes over $\F_3$ and assisted in drafting
and verifying the proof that they attain the stated bounds. The authors
take full responsibility for the content of this paper.

\end{document}